\documentclass[aps,prd,reprint,superscriptaddress,nofootinbib,floatfix]{revtex4-2}
\usepackage{amsmath,amssymb,amsthm,graphicx,booktabs,bm}
\usepackage[colorlinks=true,linkcolor=blue,citecolor=blue,urlcolor=blue]{hyperref}
\newtheorem{proposition}{Proposition}
\newcommand{\vb}{\mathrm{v}}
\newcommand{\gb}{\gamma}
\begin{document}
\title{Exact resistive electromagnetic fields on a Bjorken background:\\
general solution, late-time attractor, and field-driven longitudinal acceleration in quark--gluon plasma}
\author{M.~Haddadi Moghaddam}
\email{m.hadadi.1986@gmail.com}
\affiliation{Independent Researcher, Milan, Italy}
\date{\today}
\begin{abstract}
We present the general exact solution of the resistive Maxwell equations for transverse electromagnetic fields on a fixed Bjorken background, for arbitrary initial rapidity profiles (\emph{exact} refers to the Maxwell fields; the fluid response is treated to linear order).
Each mode is a combination of Kummer functions of $\sigma\tau$, with coefficients from a closed-form Wronskian. At late times the solution approaches the attractor $b_y=c_\infty(\eta)/\tau$, $e_x=-c_\infty'(\eta)/(\sigma\tau^2)$,
with $c_\infty(\eta)$ given by Gamma-function ratios of the initial data, reached only for $\tau\gg1/\sigma\approx43$~fm ($\sigma=0.023$~fm$^{-1}$), beyond the plasma lifetime. The solution extends and generalizes the separable accelerating-expansion solution of Ref.~\cite{HaddadiMoghaddam:2020ihi}, whose Maxwell part has the same leading-term form as this attractor at late times, with the rapidity profile fixed by the initial conditions, and the integer-mode solutions of Ref.~\cite{Kord:2019nko}, which are its imaginary-wave-number members; it also extends to $\sigma\propto\tau^{-a}$ ($a<1$).
The integrability condition of the separable ansatz holds exactly for $c=\text{const}$; for the profile of Ref.~\cite{HaddadiMoghaddam:2020ihi}, a nonlinear evolution agrees with the $\tau$-first marching of numerical benchmarks to within $2.8\%$ at the sampled points $|\eta|\le1$, $1\le\tau\le3$~fm.
Coupling the exact fields to the linearized fluid, we isolate the field-driven longitudinal acceleration. For the realistic initial fields of Refs.~\cite{Gursoy:2014aka,Gursoy:2018yai}
(RHIC Au+Au 200~GeV, LHC Pb+Pb 2.76~TeV, $\sigma=0.023$ and $0.0294$~fm$^{-1}$, $\epsilon_0=10$~GeV/fm$^3$) we find $|Y-\eta|\le2.3\times10^{-5}$ and $\lambda-1=(3.8$--$5.3)\times10^{-6}$ at $\tau=1$~fm, $\eta=1$. A nonlinear Cauchy evolution shows that, in this setup, the large rapidity deviation $Y-\eta$ of the separable solution of Ref.~\cite{HaddadiMoghaddam:2020ihi} comes mainly from the initial fluid state.
At RHIC freeze-out the midrapidity $\bar\Lambda$--$\Lambda$ polarization splitting is $0.01$--$0.03\%$ for $\tau_{fo}=5$--$10$~fm, compatible with STAR~\cite{STAR:2018gyt}, and $0.12\%$ at $2.5$~fm (Bjorken freeze-out), $1.6$--$2.5\,\sigma$ above the STAR value at 200~GeV~\cite{STAR:2018gyt}. The charge-odd directed-flow slope has the sign observed by STAR~\cite{STAR:2023jdd} in peripheral collisions, but its magnitude is uncertain by more than an order of magnitude. For $\tau_{fo}=5$--$10$~fm the splitting grows by a factor of
3--5 between $y=0$ and $3$ (1.45 at $\tau_{fo}=2.5$~fm), whereas the separable profile of Ref.~\cite{HaddadiMoghaddam:2020ihi} gives a nearly flat splitting: a testable signature.
\end{abstract}
\maketitle

\section{Introduction}
Peripheral heavy-ion collisions produce the strongest electromagnetic fields known in nature, $eB\sim m_\pi^2$ at RHIC and an order of magnitude more at the LHC
\cite{Kharzeev:2007jp,Skokov:2009qp,Deng:2012pc,Tuchin:2013ie}. In vacuum these fields decay within a fraction of a fm$/c$. The electrical conductivity of the quark--gluon
plasma (QGP) slows this decay considerably \cite{Tuchin:2013apa,Tuchin:2015oka,Li:2016tel,Gursoy:2014aka,Stewart:2017zsu}. The late fields may then leave imprints on
charge-dependent directed flow \cite{Gursoy:2014aka,Gursoy:2018yai,Panda:2026lgj}, so a quantitative description of the coupled evolution of the fields
and the expanding medium is needed.

Relativistic magnetohydrodynamics (MHD) provides such a description. Analytic solutions on longitudinally boost-invariant backgrounds \cite{Bjorken:1982qr} have
played a central role: ideal-MHD extensions of Bjorken flow \cite{Roy:2015kma,Pu:2016ayh}, anomalous MHD with boost invariance \cite{Siddique:2019gqh}, and solutions with
longitudinal acceleration \cite{She:2019wdt,Liu:2026cvf}. Earlier work by the author and collaborators studied the transverse flow of magnetized Bjorken
matter in non-relativistic ideal MHD \cite{Moghaddam:2017myy}. It showed that an inhomogeneous magnetic field generalizes Bjorken flow by inducing radial
transverse expansion \cite{HaddadiMoghaddam:2017hzd,HaddadiMoghaddam:2019kus}. It also contributed to the first (3+1)D ideal-MHD simulations of heavy-ion collisions with
ECHO-QGP \cite{Inghirami:2016iru,Inghirami:2018ziv}; see also Ref.~\cite{Roy:2017yvg} for reduced MHD.

Resistive effects were included in Refs.~\cite{Kord:2019nko,HaddadiMoghaddam:2020ihi}. In Ref.~\cite{Kord:2019nko} the resistive Maxwell equations on a Bjorken background were
solved by separation of variables with $\cosh(m\eta)$ and $\sinh(m\eta)$ profiles, and the linearized fluid response was computed. In Ref.~\cite{HaddadiMoghaddam:2020ihi}
a solution of RRMHD with accelerating longitudinal expansion was obtained from the separable ansatz $e_x=-h\sinh(Y-\eta)$, $b_y=h\cosh(Y-\eta)$, $h=c(\eta)/\tau$. The present work extends and generalizes Ref.~\cite{HaddadiMoghaddam:2020ihi}: at late times the fields take the same leading-term form as in Ref.~\cite{HaddadiMoghaddam:2020ihi}, but the rapidity profile is fixed by the initial conditions (Sec.~\ref{sec:maxwell}), while for $c\neq\text{const}$ the fluid part of the separable construction is described here through initial data and linear response [Sec.~\ref{sec:consistency}, Proposition~\ref{prop:int}]. That
solution has since served as a benchmark for the first RRMHD code in Milne coordinates \cite{Nakamura:2022wqr} and for (3+1)D hydrodynamics with
electromagnetic sources \cite{Panda:2026lgj}, both of which report good agreement in the central rapidity region. Exact Maxwell solutions for charges carried by
Bjorken and Gubser flows (without Ohmic conductivity in the analytic part) were recently given in Ref.~\cite{Francao:2026zed}. Green's-function solutions for
participant sources on a Bjorken background were given in Ref.~\cite{Dash:2023kvr}.

The new results of this work, which extend Refs.~\cite{Kord:2019nko,HaddadiMoghaddam:2020ihi}, are the following.
(i) We give the general exact solution of the resistive Maxwell equations on a Bjorken background for arbitrary rapidity profiles, in terms of Kummer functions,
including a closed form for the late-time profile $c_\infty(\eta)$. At late times the fields take the same leading-term form as in Ref.~\cite{HaddadiMoghaddam:2020ihi}, with the rapidity profile fixed by the initial conditions, and the integer modes of Ref.~\cite{Kord:2019nko}
as special members. (ii) We derive the integrability condition of the separable ansatz and quantify how well it holds. (iii) We couple the exact fields to the
linearized fluid equations and use realistic initial fields \cite{Gursoy:2014aka}. (iv) With a nonlinear Cauchy evolution we separate the field-driven part of the longitudinal acceleration from the part carried by the
initial flow profile. (v) We predict the $\bar\Lambda$--$\Lambda$ polarization splitting and the charge-odd directed flow at RHIC, including a rapidity-growth signature that distinguishes the two complete model setups, which differ in the initial field profile and in its evolution. A temperature-dependent conductivity is also treated in closed form.

\section{Setup}\label{sec:setup}
We use Milne coordinates $(\tau,x,y,\eta)$ with $g_{\mu\nu}=\mathrm{diag}(-1,1,1,\tau^2)$, an ideal fluid with $P=\kappa\epsilon$ ($\kappa=1/3$), Ohm's law
$J^\mu=\rho u^\mu+\sigma e^\mu$, and the fluid velocity $u^\mu=\gb(1,0,0,\vb/\tau)$ with $\gb=\cosh(Y-\eta)$, $\vb=\tanh(Y-\eta)$. The comoving fields are
$e^\mu=(0,e_x,0,0)$ and $b^\mu=(0,0,b_y,0)$. Energy and momentum conservation give \cite{HaddadiMoghaddam:2020ihi}
\begin{align}
(\tau\partial_\tau+\vb\partial_\eta)\epsilon+(\epsilon+P)(\tau\vb\,\partial_\tau Y+\partial_\eta Y)&=\gb^{-1}\tau\sigma\,e_x^2,\label{eq:eq1}\\
(\epsilon+P)(\tau\partial_\tau+\vb\partial_\eta)Y+(\tau\vb\,\partial_\tau+\partial_\eta)P&=\gb^{-1}\tau\sigma\,e_x b_y.\label{eq:eq2}
\end{align}
With the ansatz $e_x=-h\sinh(Y-\eta)$, $b_y=h\cosh(Y-\eta)$, Maxwell's equations give
\begin{equation}
h=\frac{c(\eta)}{\tau},\qquad \sinh(Y-\eta)=\frac{c'(\eta)}{\sigma\tau\,c(\eta)},\label{eq:hY}
\end{equation}
so that $e_x=-c'/(\sigma\tau^2)$ and $\lambda\equiv Y/\eta=1+\eta^{-1}\sinh^{-1}[c'/(\sigma\tau c)]$. Reference~\cite{HaddadiMoghaddam:2020ihi} chose
$c=c_0\cosh(\alpha\eta)$ with $\alpha=0.1$, $\sigma=0.023$~fm$^{-1}$, $\tau_0=0.5$~fm and $c_0/\tau_0=0.0018$~GeV$^2/e$. Since the units are not unique in Refs.~\cite{Kord:2019nko,HaddadiMoghaddam:2020ihi}, we state our reading explicitly:
$e\,c_0/\tau_0=eB(\tau_0)=0.0018$~GeV$^2$, i.e.\ $c_0=9.0\times10^{-4}$~GeV$^2$fm in the units of $c=\tau\,e b_y$ used below. Inserting $Y$ into Eqs.~(\ref{eq:eq1})--(\ref{eq:eq2})
yields two first-order equations for $\epsilon$:
\begin{equation}
\partial_\tau\epsilon+\frac{1+\kappa}{\tau}A\,\epsilon=B,\qquad \partial_\eta\epsilon+H\epsilon=G,\label{eq:eqe}
\end{equation}
whose coefficients $A,B,H,G$ (given in Ref.~\cite{HaddadiMoghaddam:2020ihi}) we have re-derived symbolically and confirmed to ten significant digits.
The separable solution carries a sizable rapidity shift already at $\tau_0$, e.g.\ $Y-\eta=0.784$ at $\eta=1$, and $\lambda(\tau_0,0)=1.870$. Such an $O(1)$ initial
flow cannot be generated by the fields, whose energy density is $2.3\times10^{-4}$ of $\epsilon_0=10$~GeV/fm$^3$ for these parameters; it is part of the initial data of the separable solution, as analyzed in Sec.~\ref{sec:origin}.

\section{Consistency condition of the separable ansatz}\label{sec:consistency}
Once $c(\eta)$ is chosen, Eqs.~(\ref{eq:eqe}) form two equations for one unknown. Writing them as $\partial_\tau\epsilon=p_0+p_1\epsilon$, $\partial_\eta\epsilon=q_0+q_1\epsilon$ with
$p_1=-(1+\kappa)A/\tau$, $p_0=B$, $q_1=-H$ and $q_0=G$, equality of mixed derivatives requires
\begin{gather}
I_0+I_1\epsilon=0,\qquad I_1=\partial_\eta p_1-\partial_\tau q_1,\nonumber\\
I_0=\partial_\eta p_0-\partial_\tau q_0+p_1q_0-q_1p_0.\label{eq:integrability}
\end{gather}
A family of solutions with a free normalization $\epsilon_0$, as used in Ref.~\cite{HaddadiMoghaddam:2020ihi}, requires $I_0\equiv0$ and $I_1\equiv0$. If $I_1\not\equiv0$, the
algebraic relation $\epsilon=-I_0/I_1$ fixes $\epsilon$ completely, and this function does not in general satisfy both equations~(\ref{eq:eqe}). $I_1$ depends only on the kinematics.
With $W=c'/c$ and $u=1/(\sigma\tau)$, a symbolic expansion gives
\begin{multline}
\tau I_1=-(1+\kappa)(W''-W)\,u+\frac{2(\kappa^2-1)}{\kappa}WW'\,u^2\\
-\frac{(1+\kappa)W}{2\kappa}\big[3\kappa W^2+(\kappa-2)WW''\\
+2(\kappa-2)W'^2\big]u^3+O(u^4).\label{eq:I1}
\end{multline}
\begin{proposition}\label{prop:int}
For $\kappa\neq1$ and positive $c\in C^3$, $I_1=0$ on an open interval of $\tau$ holds if and only if $c=\text{const}$.
\end{proposition}
\begin{proof}
$\tau I_1$ is analytic in $u$ near $u=0$, so all coefficients of Eq.~(\ref{eq:I1}) vanish. The $u^2$ term gives $WW'=0$, hence $W$ is constant wherever $W\neq0$; the $u$ term then
gives $W=W''=0$. Conversely, $c=\text{const}$ gives $I_0=I_1=0$ (Bjorken flow).
\end{proof}
\noindent Hence, for $c'\neq0$, the separable fields together with the prescribed $Y(\tau,\eta)$ do not admit a free-$\epsilon_0$ family of exact solutions of the coupled system; the
Maxwell part of the solution of Ref.~\cite{HaddadiMoghaddam:2020ihi} remains exact.
For $c'\neq0$ the condition is satisfied approximately. In practice $\epsilon$ is obtained by marching in $\tau$ and $\eta$ \cite{HaddadiMoghaddam:2020ihi,Nakamura:2022wqr}; the size of $I_1$ then
controls how much the result depends on the marching order. Table~\ref{tab:path} shows the two orders and a full nonlinear initial-value (Cauchy) evolution of
Eqs.~(\ref{eq:eq1})--(\ref{eq:eq2}) started from the same data (Sec.~\ref{sec:origin}); we take the comparison with this evolution as the primary measure. On the 33 sampled points
$\tau=1,2,3$~fm, $\eta=0,0.1,\dots,1$, the $\tau$-first order, used in the benchmarks of Refs.~\cite{Nakamura:2022wqr,Panda:2026lgj}, differs from the Cauchy evolution by at most $2.8\%$, consistent with the
agreement reported there; the $\eta$-first order differs by at most $4.7\%$, and the two orders differ from each other by at most $5.9\%$ (at $\tau=3$~fm, $\eta=0.7$). The deviation grows at
larger rapidity: at $(\tau,\eta)=(3~\text{fm},2)$ the two orders differ by $63\%$ (with $c_0/\tau_0=0.0018$~GeV$^2$ and $\epsilon_0=10$~GeV/fm$^3$).
\begin{table}[t]\centering\footnotesize
\caption{$\epsilon(\tau,\eta)/\epsilon_0$ for $c=c_0\cosh(0.1\eta)$, $\sigma=0.023$~fm$^{-1}$, $\epsilon_0=10$~GeV/fm$^3$ ($\epsilon_0=1$~GeV/fm$^3$ changes the entries by at most one
unit in the last digit). Subset of the 33 sampled points. $\Delta_{12}$: relative difference between the marching orders; $\Delta_{2C}$: $\tau\to\eta$ vs.\ Cauchy.}
\label{tab:path}
\begin{tabular}{ccccccc}\toprule
$\tau$ [fm] & $\eta$ & $\eta\to\tau$ & $\tau\to\eta$ & Cauchy & $\Delta_{12}$ & $\Delta_{2C}$\\\midrule
1 & 0.5 & 0.23079 & 0.22420 & 0.22860 & 0.029 & 0.019\\
1 & 1 & 0.22404 & 0.22823 & 0.22900 & 0.018 & 0.003\\
2 & 0.5 & 0.06995 & 0.06737 & 0.06877 & 0.038 & 0.020\\
2 & 1 & 0.07184 & 0.07154 & 0.07144 & 0.004 & 0.001\\
3 & 0 & 0.03490 & 0.03490 & 0.03591 & 0 & 0.028\\
3 & 0.5 & 0.03707 & 0.03551 & 0.03630 & 0.044 & 0.022\\
3 & 1 & 0.03832 & 0.03736 & 0.03726 & 0.025 & 0.003\\\bottomrule
\end{tabular}
\end{table}
The Proposition suggests a natural generalization: keep the exact fields, but let the fluid respond dynamically rather than through a prescribed $Y(\tau,\eta)$. This is done in
Secs.~\ref{sec:maxwell}--\ref{sec:linear}.

\section{General exact solution on a Bjorken background}\label{sec:maxwell}
We take Bjorken flow, $Y=\eta$, as the background. This is consistent to leading order in the field energy, which is $\lesssim1.3\times10^{-3}$ of $\epsilon$ at RHIC and $\lesssim1.6\times10^{-3}$ at the LHC for the
realistic fields of Sec.~\ref{sec:gursoy} ($\epsilon_0=10$~GeV/fm$^3$). The $O(1)$ initial flow of the separable solution ($\lambda=1.87$ at $\tau_0$) is not part of this background; its role is discussed in Sec.~\ref{sec:origin}. With $\tilde B=\tau b_y$, $\tilde E=\tau e_x$ and $s=\ln\tau$, the resistive Maxwell equations
\cite{Kord:2019nko,HaddadiMoghaddam:2020ihi} become
\begin{equation}
\partial_s\tilde B=-\partial_\eta\tilde E,\qquad \partial_s\tilde E=-\partial_\eta\tilde B-\sigma\tau\,\tilde E.\label{eq:maxB}
\end{equation}
\subsection{Fourier--Kummer representation}
With $\tilde B=\int\frac{dk}{2\pi}e^{ik\eta}b_k(\tau)$ and similarly for $\tilde E$, Eq.~(\ref{eq:maxB}) gives $e_k=(i\tau/k)\,\partial_\tau b_k$ and
\begin{equation}
\tau^2b_k''+\tau(1+\sigma\tau)\,b_k'+k^2b_k=0 .\label{eq:modeode}
\end{equation}
With $x=\sigma\tau$, the indicial exponents at $x=0$ are $\pm ik$. Writing $b_k=x^{\pm ik}g$ yields Kummer's equation in $-x$, so
\begin{equation}
\begin{split}
b_k&=A_kf_+(\sigma\tau)+B_kf_-(\sigma\tau),\\
f_\pm(x)&=x^{\pm ik}\,{}_1F_1(\pm ik;1\pm2ik;-x).
\end{split}\label{eq:kummer}
\end{equation}
For $\sigma\to0$, $f_\pm\to e^{\pm ik\ln x}$ and $\tilde B=F(\eta+\ln\tau)+G(\eta-\ln\tau)$, i.e.\ free propagation along the light cone. The $k=0$ mode has constant $\tilde B$ and
$\tilde E\propto e^{-\sigma\tau}$.

\subsection{Coefficients from initial data}
Given $\beta_k=b_k(\tau_0)$ and $\varepsilon_k=e_k(\tau_0)$, we have $db_k/dx|_{x_0}=\gamma_k\equiv-ik\varepsilon_k/x_0$ with $x_0=\sigma\tau_0$. Abel's identity with the normalization $f_\pm\simeq x^{\pm ik}$
gives the Wronskian
\begin{equation}
\mathcal W[f_+,f_-]=-\frac{2ik}{x}e^{-x},\label{eq:wronskian}
\end{equation}
and therefore
\begin{gather}
A_k=\frac{\beta_kf_-'(x_0)-\gamma_kf_-(x_0)}{\mathcal W(x_0)},\nonumber\\ B_k=\frac{\gamma_kf_+(x_0)-\beta_kf_+'(x_0)}{\mathcal W(x_0)}.\label{eq:AB}
\end{gather}
At $k=0$ both $\mathcal W$ and the numerators of Eq.~(\ref{eq:AB}) vanish, since $f_+=f_-=1$ and $\gamma_0=0$. The limit $k\to0$ is regular:
$b_0(\tau)=\beta_0$ and $\tilde E_0(\tau)=\varepsilon_0\,e^{-\sigma(\tau-\tau_0)}$, which follow directly from Eq.~(\ref{eq:maxB}). On the periodic grid the $k=0$ Fourier mode is evaluated with these
expressions, and Eq.~(\ref{eq:AB}) is used only for $k\neq0$. Appendix~\ref{app:numerics} lists the numerical checks of Eqs.~(\ref{eq:kummer})--(\ref{eq:AB}).

\subsection{Late-time attractor}
Using $\,{}_1F_1(a;b;z)\simeq\Gamma(b)(-z)^{-a}/\Gamma(b-a)$ for $z\to-\infty$ \cite{DLMF}, $f_\pm(x)\to\Gamma(1\pm2ik)/\Gamma(1\pm ik)$, and
\begin{equation}
\begin{split}
\hat c_\infty(k)&=A_k\frac{\Gamma(1+2ik)}{\Gamma(1+ik)}+B_k\frac{\Gamma(1-2ik)}{\Gamma(1-ik)},\\
c_\infty(\eta)&=\int\frac{dk}{2\pi}e^{ik\eta}\hat c_\infty(k).
\end{split}\label{eq:cinf}
\end{equation}
For $\sigma\tau\gg1$, Eq.~(\ref{eq:modeode}) gives $e_k\simeq-ikb_k/(\sigma\tau)$, hence
\begin{equation}
b_y\to\frac{c_\infty(\eta)}{\tau},\qquad e_x\to-\frac{c_\infty'(\eta)}{\sigma\tau^2},\label{eq:attractor}
\end{equation}
At late times the fields thus take the same leading-term form as in Ref.~\cite{HaddadiMoghaddam:2020ihi}, but the rapidity profile $c_\infty(\eta)$ is fixed by the initial conditions through
Eq.~(\ref{eq:cinf}). For a general profile, Eq.~(\ref{eq:attractor}) is the leading term of the late-time expansion on the fixed Bjorken background rather than a solution at finite $\tau$: inserting
$\tilde B=c_\infty(\eta)$ and $\tilde E=-c_\infty'(\eta)/(\sigma\tau)$ into Eq.~(\ref{eq:maxB}), the first equation leaves a residual $-c_\infty''(\eta)/(\sigma\tau)$ and the second a residual $c_\infty'(\eta)/(\sigma\tau)$.
Both residuals vanish for $c_\infty=\text{const}$, and both are suppressed by $1/(\sigma\tau)$ at late times. Continuing the expansion in powers of $1/(\sigma\tau)$, the first subleading term of the physical magnetic field is
\begin{equation}
b_y=\frac{c_\infty(\eta)}{\tau}-\frac{c_\infty''(\eta)}{\sigma\tau^2}+\cdots.
\end{equation}
The Maxwell solution of Ref.~\cite{HaddadiMoghaddam:2020ihi} remains exact on its own accelerating background, where $Y$ follows Eq.~(\ref{eq:hY}). The late-time form (\ref{eq:attractor}) therefore plays the role of an attractor of the general solution, and
Eq.~(\ref{eq:cinf}) determines its profile from the initial fields. For $\sigma=0.023$~fm$^{-1}$, $\sigma\tau\le0.23$ for $\tau\le10$~fm, and the attractor is reached only for $\tau\gg1/\sigma\approx43$~fm. The full solution (\ref{eq:kummer}) is
therefore needed during the QGP stage, and $c_\infty$ describes the asymptotic profile.

\subsection{Integer modes as special cases}
The separable solutions of Ref.~\cite{Kord:2019nko}, with $\cosh(m\eta)$, $\sinh(m\eta)$ profiles and $e^{-\sigma\tau}$ times polynomials in $\sigma\tau$, correspond to imaginary wave number
$k=\pm im$ in Eq.~(\ref{eq:modeode}). For instance, $\tilde B\propto e^{-x}/x$, $e^{-x}(6+2x)/x^2$ and $e^{-x}(60+24x+3x^2)/x^3$ for $m=1,2,3$ solve
$x^2f''+x(1+x)f'-m^2f=0$ exactly (checked symbolically). The Fourier representation (\ref{eq:kummer}) adds real $k$, i.e.\ initial profiles that decay at large $|\eta|$, as realistic fields do
(Fig.~\ref{fig:fields}).

\subsection{Temperature-dependent conductivity}\label{sec:sigmaT}
For $\sigma\propto T$ and Bjorken cooling $T\propto\tau^{-1/3}$, $\sigma(\tau)=\sigma_0(\tau_0/\tau)^{a}$ with $a=1/3$. Equation~(\ref{eq:maxB}) still holds with $\sigma\to\sigma(\tau)$, and the
mode equation reads $\partial_s^2b_k+\sigma(\tau)\tau\,\partial_sb_k+k^2b_k=0$. For $a<1$ define
\begin{equation}
w=\frac{\sigma(\tau)\,\tau}{1-a},\qquad k'=\frac{k}{1-a}.\label{eq:wk}
\end{equation}
Since $dw/ds=(1-a)w$, the mode equation becomes $w^2b_{ww}+w(1+w)b_w+k'^2b=0$, i.e.\ Eq.~(\ref{eq:modeode}) with $(x,k)\to(w,k')$. All results above carry over:
$f_\pm=w^{\pm ik'}\,{}_1F_1(\pm ik';1\pm2ik';-w)$, $db_k/dw|_{w_0}=-ik\varepsilon_k/[(1-a)w_0]$, and $c_\infty$ follows from Eq.~(\ref{eq:cinf}) with $k\to k'$. Since $w\to\infty$ for $a<1$, the
attractor (\ref{eq:attractor}) exists with $\sigma\to\sigma(\tau)$. We verified the closed form against a direct numerical solution (relative difference $\le3.6\times10^{-9}$ at $\tau=1,3,10$~fm).

\section{Linear fluid response}\label{sec:linear}
We set $Y=\eta+y$ and $\epsilon=\epsilon_B(\tau)+\delta\epsilon$, with $\epsilon_B=\epsilon_0(\tau_0/\tau)^{1+\kappa}$, and treat $y$, $\delta\epsilon/\epsilon_B$ and $e_x^2,b_y^2$ (relative to $\epsilon_B$) as first-order small.
Equations~(\ref{eq:eq1})--(\ref{eq:eq2}) then give
\begin{align}
\tau\partial_\tau\delta\epsilon+(1+\kappa)\delta\epsilon+(1+\kappa)\epsilon_B\,\partial_\eta y&=\tau\sigma\,e_x^2,\label{eq:lin1}\\
(1+\kappa)\epsilon_B[\tau\partial_\tau y+(1-\kappa)y]+\kappa\,\partial_\eta\delta\epsilon&=\tau\sigma\,e_xb_y,\label{eq:lin2}
\end{align}
which coincide with the linear system of Ref.~\cite{Kord:2019nko} and which we checked symbolically. With $\hat d=\delta\epsilon/\epsilon_B$:
\begin{align}
\partial_s\hat d&=-(1+\kappa)\partial_\eta y+\frac{\sigma\tilde E^2}{\tau\epsilon_B},\nonumber\\
\partial_sy&=-(1-\kappa)y-\frac{\kappa}{1+\kappa}\partial_\eta\hat d+\frac{\sigma\tilde E\tilde B}{(1+\kappa)\tau\epsilon_B}.\label{eq:sysL}
\end{align}
Together with Eq.~(\ref{eq:maxB}) this is a closed hyperbolic system, with field characteristics of speed $\pm1$ and sound characteristics of speed $\pm\sqrt\kappa$ in $(s,\eta)$. The homogeneous
solution $y\propto\tau^{-(1-\kappa)}$ is the inertial decay of an initial rapidity shift; it corresponds to the $A_0(\tau_0/\tau)^{2/3}$ term of Ref.~\cite{Kord:2019nko}. The field-driven
part is the particular solution with $y=\hat d=0$ at $\tau_0$, and it scales exactly as $B_0^2/\epsilon_0$. We solve the system pseudo-spectrally in $\eta$ (periodic box $[-L,L)$, $N$ modes)
with an eighth-order Runge--Kutta integrator in $s$ (Appendix~\ref{app:numerics}). Physical fields are $eB/e$ in Heaviside--Lorentz units, $e=0.3028$. We take $\epsilon_0=10$~GeV/fm$^3$ throughout (including Tables~\ref{tab:path} and \ref{tab:ivp}); field-driven results scale as $1/\epsilon_0$.

\section{Realistic initial fields}\label{sec:gursoy}
We take the conducting-medium fields of G\"ursoy, Kharzeev and Rajagopal \cite{Gursoy:2014aka} (see also \cite{Gursoy:2018yai}) for spectators and participants. The nuclei are uniform spheres with
$R=7$~fm and $b=7$~fm, the participant rapidity distribution is $\propto e^{aY_b}$ with $a=1/2$, and the beam rapidity is $Y_0=5.4$ (RHIC Au+Au, 200~GeV) or $8.0$ (LHC Pb+Pb, 2.76~TeV). The fields are
evaluated at $x_\perp=0$ and converted to comoving Milne components, $B_y^{\rm cm}=\cosh\eta\,B_y-\sinh\eta\,E_x$ and $E_x^{\rm cm}=\cosh\eta\,E_x-\sinh\eta\,B_y$, at $\tau_0=0.5$~fm. Unlike the $\tau$-rescaled fields $\tilde B=\tau b_y$ and $\tilde E=\tau e_x$ of Sec.~\ref{sec:maxwell}, the comoving components $B_y^{\rm cm}=b_y$ and $E_x^{\rm cm}=e_x$ are not multiplied by $\tau$. For the lab electric
field of each source we use $E_x=B_y/\beta$, which follows from the wave equations of Ref.~\cite{Gursoy:2014aka}. Our implementation reproduces the conducting-medium curve of Fig.~2 of
Ref.~\cite{Gursoy:2014aka}. We use $\sigma=0.023$~fm$^{-1}$ ($4.5$~MeV), the value chosen in Ref.~\cite{Gursoy:2014aka} ($C_{\rm em}^{-1}\sigma/T=0.3$ at $T=255$~MeV) and also adopted in
Refs.~\cite{Gursoy:2018yai,HaddadiMoghaddam:2020ihi}, and, for comparison, $0.0294$~fm$^{-1}$ ($5.8$~MeV), the lattice value of Ref.~\cite{Ding:2010ga} used in Refs.~\cite{Tuchin:2015oka,Stewart:2017zsu}.

\begin{figure*}[t]\centering
\includegraphics[width=0.85\textwidth]{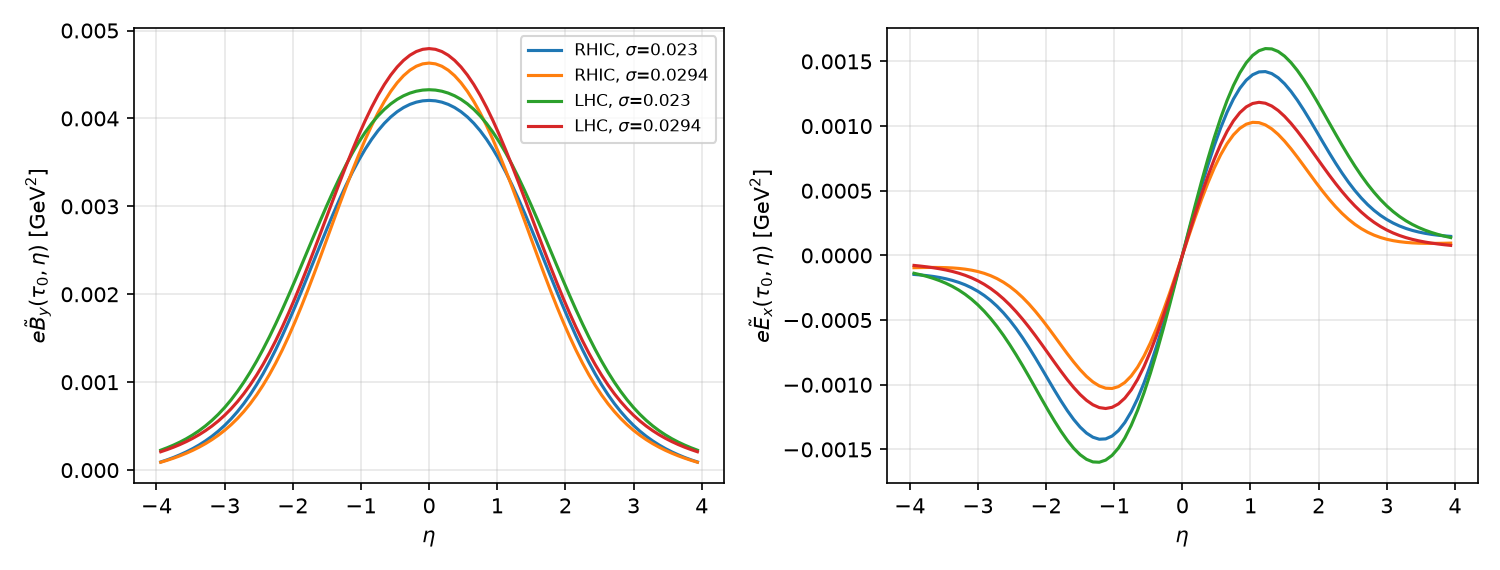}
\caption{Comoving Milne components of the G\"ursoy--Kharzeev--Rajagopal fields \cite{Gursoy:2014aka} at $\tau_0=0.5$~fm, $x_\perp=0$ ($\sigma$ in fm$^{-1}$).}
\label{fig:fields}
\end{figure*}

At $\tau_0$ and $\eta=0$ we find $e B_y^{\rm cm}=4.205$, $4.630$, $4.327$ and $4.794\times10^{-3}$~GeV$^2$ for RHIC ($\sigma=0.023$, $0.0294$) and LHC ($0.023$, $0.0294$), respectively; spectators
contribute about 90\%. The rapidity profiles are shown in Fig.~\ref{fig:fields}.

\begin{figure*}[t]\centering
\includegraphics[width=0.9\textwidth]{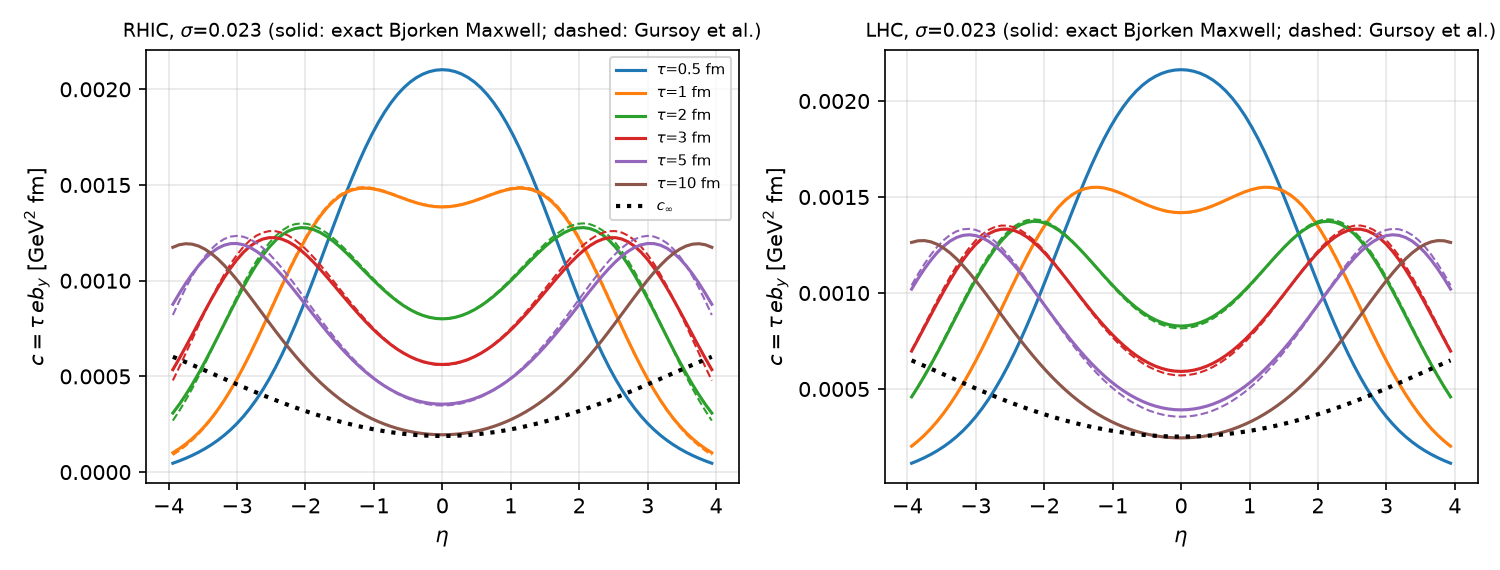}
\caption{$c(\tau,\eta)=\tau e b_y^{\rm cm}$ from the exact solution (solid), from the field model of Ref.~\cite{Gursoy:2014aka} (dashed), and the late-time attractor $c_\infty$ of Eq.~(\ref{eq:cinf}) (dotted).}
\label{fig:c}
\end{figure*}

\paragraph{Exact evolution versus the field model's own time dependence.}
We use the fields in two ways. In (A) they are initial data for the exact solution (\ref{eq:kummer}). In (B) the G\"ursoy fields drive the fluid at every $\tau$ (48 logarithmically spaced times,
cubic interpolation). Up to $\tau=3$~fm the two time dependences agree to within 3\% of the profile maximum; pointwise, the largest relative deviation on $|\eta|\le3$ at $\tau=3$~fm is 2.7\% (RHIC) and
3.7\% (LHC, at $\eta=0$) (Table~\ref{tab:cons}). At later times, the contribution of the sources, which are kept in (B), becomes
visible. Figure~\ref{fig:c} shows $c(\tau,\eta)=\tau e b_y^{\rm cm}$: the initial peak spreads along the light cone while $c$ relaxes toward $c_\infty$. At $\eta=0$ the attractor (Table~\ref{tab:cinf}) is
4.8 (RHIC) and 3.6 (LHC) times smaller than $c_0=9.0\times10^{-4}$~GeV$^2$fm of Ref.~\cite{HaddadiMoghaddam:2020ihi} (with the reading $eB(\tau_0)=0.0018$~GeV$^2$ of Sec.~\ref{sec:setup}), and it rises with $|\eta|$: $c_\infty(3)/c_\infty(0)=2.43$ (RHIC) and $1.99$ (LHC). A realistic $c(\eta)$
is thus considerably more rapidity dependent than $\cosh(0.1\eta)$.
\begin{table}[t]\centering\footnotesize
\caption{$\tau b_y^{\rm cm}$ from the exact evolution (A) relative to the field model of Ref.~\cite{Gursoy:2014aka} at the same $\tau$ ($\sigma=0.023$~fm$^{-1}$). Ratio at $\eta=0$;
$\Delta_{\max}=\max|A-G|/\max|G|$ (normalized to the profile maximum); $\delta_{\max}=\max|A-G|/|G|$ (pointwise), both on $|\eta|\le3$.}
\label{tab:cons}
\begin{tabular}{ccccccc}\toprule
& \multicolumn{3}{c}{RHIC} & \multicolumn{3}{c}{LHC}\\
$\tau$ [fm] & ratio & $\Delta_{\max}$ & $\delta_{\max}$ & ratio & $\Delta_{\max}$ & $\delta_{\max}$\\\midrule
1 & 0.9989 & 0.005 & 0.007 & 1.0016 & 0.002 & 0.004\\
2 & 1.0006 & 0.018 & 0.018 & 1.0146 & 0.009 & 0.015\\
3 & 1.0050 & 0.027 & 0.027 & 1.0367 & 0.015 & 0.037\\
5 & 1.0199 & 0.035 & 0.036 & 1.1002 & 0.027 & 0.100\\\bottomrule
\end{tabular}
\end{table}
\begin{table}[t]\centering\footnotesize
\caption{$c(\tau,\eta)=\tau\,e b_y^{\rm cm}$ in $10^{-4}$~GeV$^2$fm for $\sigma=0.023$~fm$^{-1}$. Here $b_y^{\rm cm}$ is the comoving field, not multiplied by $\tau$; at $\tau_0=0.5$~fm and $\eta=0$, $c(\tau_0,0)=\tau_0\times4.205\times10^{-3}$~GeV$^2=21.03\times10^{-4}$~GeV$^2$fm (RHIC, $\sigma=0.023$~fm$^{-1}$).}
\label{tab:cinf}
\begin{tabular}{llcccc}\toprule
&& $\eta=0$ & $1$ & $2$ & $3$\\\midrule
RHIC & $c(\tau_0)$ & 21.03 & 17.84 & 9.00 & 2.54\\
& $c(3~\text{fm})$ & 5.62 & 7.43 & 11.38 & 11.11\\
& $c_\infty$ & 1.89 & 2.23 & 3.19 & 4.59\\\midrule
LHC & $c(\tau_0)$ & 21.63 & 18.84 & 10.49 & 3.56\\
& $c(3~\text{fm})$ & 5.92 & 7.82 & 12.11 & 12.54\\
& $c_\infty$ & 2.52 & 2.82 & 3.69 & 5.03\\\bottomrule
\end{tabular}
\end{table}

\begin{figure*}[t]\centering
\includegraphics[width=0.9\textwidth]{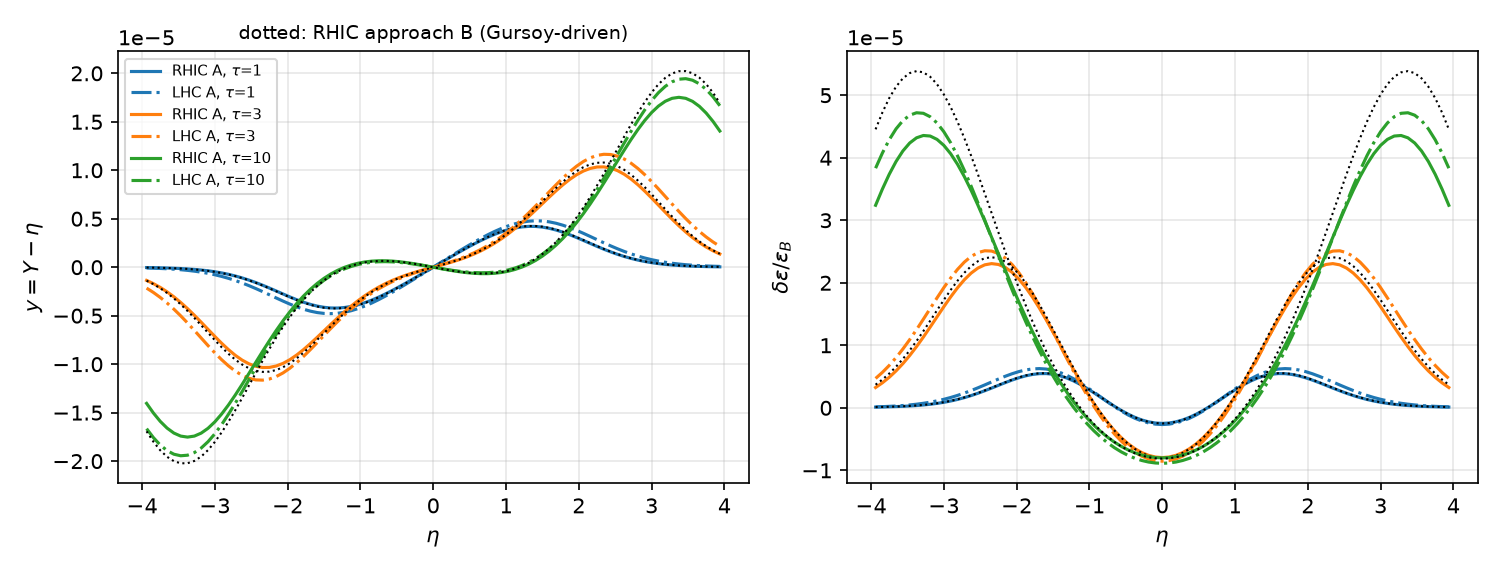}
\caption{Field-driven rapidity shift $y=Y-\eta$ and energy-density perturbation for approach (A) (RHIC solid, LHC dash-dotted) and (B) (RHIC, dotted), $\sigma=0.023$~fm$^{-1}$.}
\label{fig:y}
\end{figure*}

\begin{figure}[t]\centering
\includegraphics[width=\columnwidth]{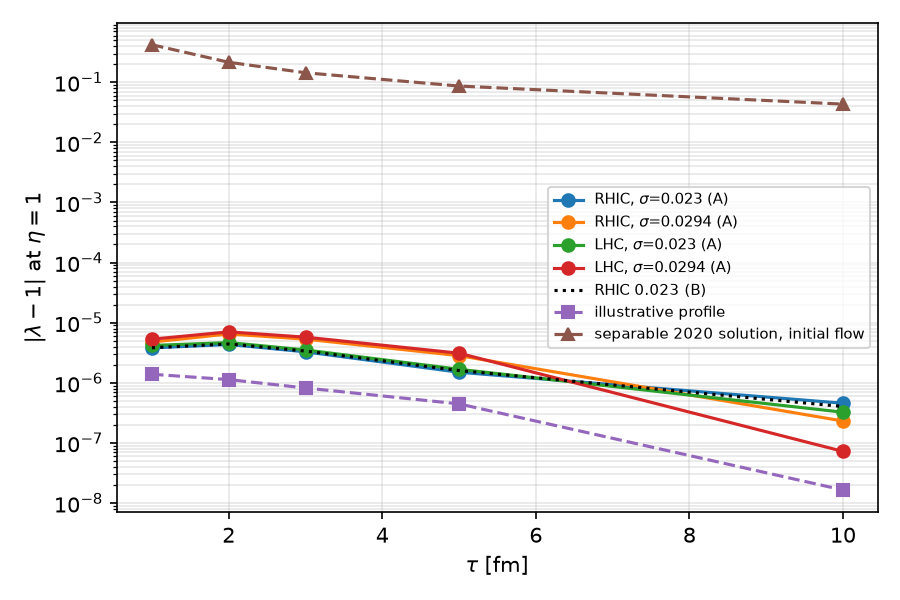}
\caption{$|\lambda-1|$ at $\eta=1$: field-driven part for realistic fields and for a simple spectator-like profile, compared with the total of the separable solution of Ref.~\cite{HaddadiMoghaddam:2020ihi}, which is dominated by the initial
flow profile (Sec.~\ref{sec:origin}). At $\tau=10$~fm the field-driven values are negative.}
\label{fig:lam}
\end{figure}

\paragraph{Field-driven fluid response.}
Table~\ref{tab:back} and Figs.~\ref{fig:y}--\ref{fig:lam} summarize the response. In all four cases $\max_{|\eta|\le3}|y|\le2.3\times10^{-5}$ and $|\lambda-1|\le7.8\times10^{-6}$ (at $\eta=1$ and $3$) for
$\tau\le10$~fm. At $(\tau,\eta)=(1~\text{fm},1)$, $\lambda-1=(3.8$--$5.3)\times10^{-6}$. Approaches (A) and (B) agree to 5\% in $\max|y|$ for $\tau\le3$~fm. Increasing $\sigma$ from 0.023 to
0.0294~fm$^{-1}$ increases $\max|y|$ by 17--35\%. The field-driven acceleration is of order $10^{-6}$--$10^{-5}$. At $\eta>0$ it is positive for $\tau\lesssim3$~fm and becomes negative at $\eta=1$ by $\tau=10$~fm. Its sign is set by the source
$\sigma e_xb_y$ in Eq.~(\ref{eq:lin2}): for the realistic fields $\tilde E=\tau e_x>0$ at $\eta>0$ (Faraday induction from the decaying field), so $e_xb_y>0$. For the separable profile,
$e_xb_y=-cc'/(\sigma\tau^3)<0$ at $\eta>0$, and the field-driven part is negative (Sec.~\ref{sec:origin} and Table~\ref{tab:ivp}), as is the field-driven term of Ref.~\cite{Kord:2019nko}.
The two signs therefore reflect the different field profiles.
\begin{table*}[t]\centering\footnotesize
\caption{Field-driven linear response with realistic initial fields (maximum over $|\eta|\le3$; $\lambda-1=y/\eta$; $\epsilon_0=10$~GeV/fm$^3$). (A): exact evolution; (B): fields of Ref.~\cite{Gursoy:2014aka} at all $\tau$.}
\label{tab:back}
\begin{tabular}{lccccccccc}\toprule
& \multicolumn{3}{c}{$\max|y|$} & \multicolumn{3}{c}{$\max|\delta\epsilon/\epsilon_B|$} & \multicolumn{3}{c}{$\lambda-1$ at $\eta=1$}\\
case & 1 fm & 3 fm & 10 fm & 1 fm & 3 fm & 10 fm & 1 fm & 3 fm & 10 fm\\\midrule
RHIC 0.023 (A) & $4.21\times10^{-6}$ & $1.03\times10^{-5}$ & $1.60\times10^{-5}$ & $5.48\times10^{-6}$ & $2.31\times10^{-5}$ & $4.20\times10^{-5}$ & $3.80\times10^{-6}$ & $3.27\times10^{-6}$ & $-4.6\times10^{-7}$\\
RHIC 0.023 (B) & $4.25\times10^{-6}$ & $1.08\times10^{-5}$ & $1.80\times10^{-5}$ & $5.54\times10^{-6}$ & $2.41\times10^{-5}$ & $5.01\times10^{-5}$ & $3.83\times10^{-6}$ & $3.37\times10^{-6}$ & $-4.0\times10^{-7}$\\
RHIC 0.0294 (A) & $4.91\times10^{-6}$ & $1.28\times10^{-5}$ & $2.14\times10^{-5}$ & $5.55\times10^{-6}$ & $2.73\times10^{-5}$ & $5.31\times10^{-5}$ & $4.76\times10^{-6}$ & $5.33\times10^{-6}$ & $-2.3\times10^{-7}$\\
LHC 0.023 (A) & $4.79\times10^{-6}$ & $1.16\times10^{-5}$ & $1.72\times10^{-5}$ & $6.27\times10^{-6}$ & $2.51\times10^{-5}$ & $4.42\times10^{-5}$ & $4.18\times10^{-6}$ & $3.52\times10^{-6}$ & $-3.2\times10^{-7}$\\
LHC 0.023 (B) & $4.82\times10^{-6}$ & $1.20\times10^{-5}$ & $1.90\times10^{-5}$ & $6.34\times10^{-6}$ & $2.61\times10^{-5}$ & $4.99\times10^{-5}$ & $4.20\times10^{-6}$ & $3.59\times10^{-6}$ & $-3.6\times10^{-7}$\\
LHC 0.0294 (A) & $5.59\times10^{-6}$ & $1.43\times10^{-5}$ & $2.33\times10^{-5}$ & $6.34\times10^{-6}$ & $2.97\times10^{-5}$ & $5.69\times10^{-5}$ & $5.32\times10^{-6}$ & $5.75\times10^{-6}$ & $-7.2\times10^{-8}$\\\bottomrule
\end{tabular}
\end{table*}

\begin{figure*}[t]\centering
\includegraphics[width=0.75\textwidth]{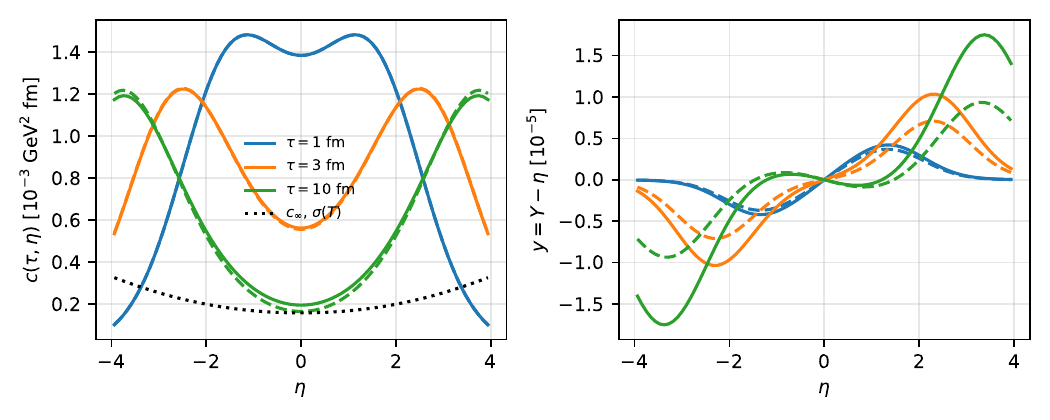}
\caption{Constant $\sigma=0.023$~fm$^{-1}$ (solid) vs.\ $\sigma(\tau)=0.023(\tau_0/\tau)^{1/3}$~fm$^{-1}$ (dashed), RHIC initial fields. Left: $c(\tau,\eta)$ and the $\sigma(\tau)$ attractor. Right: field-driven $y$.}
\label{fig:sigmaT}
\end{figure*}

\paragraph{Temperature-dependent conductivity.}
With $\sigma(\tau)=0.023(\tau_0/\tau)^{1/3}$~fm$^{-1}$ (RHIC fields), $c(\tau,0)$ is reduced by 1\% at 3~fm and 15\% at 10~fm relative to constant $\sigma$. The attractor becomes
$c_\infty=1.58$, $1.68$, $2.00$, $2.54\times10^{-4}$~GeV$^2$fm at $\eta=0,1,2,3$. The field-driven $\max|y|$ is reduced by factors of 0.87, 0.69 and 0.55 at $\tau=1$, 3 and 10~fm, and $\lambda-1$ at
$(1~\text{fm},1)$ becomes $3.3\times10^{-6}$ (Fig.~\ref{fig:sigmaT}).

\section{Origin of the longitudinal acceleration}\label{sec:origin}
The separable solution prescribes a rapidity profile $Y(\tau,\eta)$ that already at $\tau_0$ differs from $\eta$ by $O(1)$, whereas the field energy density $b_y^2/2$ is $2.3\times10^{-4}$ of $\epsilon_0=10$~GeV/fm$^3$ for $eB=0.0018$~GeV$^2$ ($1.3\times10^{-3}$ for the realistic fields of Sec.~\ref{sec:gursoy}). To separate the
contribution of the initial flow from the field-driven one, we evolve the full nonlinear Eqs.~(\ref{eq:eq1})--(\ref{eq:eq2}) as an initial-value problem on $\eta\in[-3,3]$ (301 and 601 points). We
start from the separable data $Y(\tau_0,\eta)$, $\epsilon(\tau_0,\eta)$ of Ref.~\cite{HaddadiMoghaddam:2020ihi}, with and without the field source terms; the initial profiles, grid, time stepping, boundary treatment and field switching are given in Appendix~\ref{app:repro}. Table~\ref{tab:ivp} (nonlinear fluid evolution with prescribed field sources) shows that, in this setup, switching the fields off changes $y$ by at most
$4.4\times10^{-6}$ at the points of Table~\ref{tab:ivp} (relative $\lesssim3\times10^{-5}$). As a refined estimate of the grid dependence, between 301 and 601 grid points $\Delta_F$ at the points of Table~\ref{tab:ivp} agrees to $\sim10^{-9}$ ($\epsilon_0=10$~GeV/fm$^3$), while the absolute values of $y$ change by up to $\approx8\times10^{-6}$ at these points and by up to $\approx6\times10^{-5}$ over the full domain $\eta\in[-3,3]$ (Appendix~\ref{app:numerics}); $\Delta_F$ is
meaningful because both runs share the same discretization. Its sign is negative at $\eta>0$. The linear response, Eq.~(\ref{eq:sysL}), to the same prescribed fields at $Y=\eta$ has the same sign and
a magnitude within a factor of $\sim1.5$ of $\Delta_F$ ($\Delta_{\rm lin}$ in Table~\ref{tab:ivp}; maximum ratio $1.50$), which gives the same sign. In this setup, the large rapidity deviation $Y-\eta$ of the separable solution therefore comes mainly from the initial fluid state. The inertial decay $y\propto\tau^{-(1-\kappa)}=\tau^{-2/3}$
corresponds to the homogeneous ($A_0$) term identified in Ref.~\cite{Kord:2019nko}; it is the zero-wavenumber (rapidity-uniform) case of Eq.~(\ref{eq:sysL}), whereas nonuniform modes couple to the pressure gradients. Appendix~\ref{app:repro} shows that the small on/off difference $\Delta_F$ is unchanged, within $2\times10^{-11}$, when the $\eta$ domain is enlarged or the time step is reduced. The prescribed $Y$ follows this evolution to within
0.4--3\% at $\eta=0.5$ and 2--9\% at $\eta=1$ for $\tau\le3$~fm. This explains the agreement found by numerical codes initialized with the same profile \cite{Nakamura:2022wqr,Panda:2026lgj}.
The field-driven part, isolated in Secs.~\ref{sec:linear}--\ref{sec:gursoy}, is $\lambda-1\sim10^{-6}$. This is in line with the known smallness of the magnetic effect on bulk flow \cite{Roy:2017yvg,Stewart:2017zsu}.
\begin{table}[t]\centering\footnotesize
\caption{Nonlinear fluid evolution with prescribed field sources: Cauchy evolution of the full nonlinear Eqs.~(\ref{eq:eq1})--(\ref{eq:eq2}) from the separable initial data ($\epsilon_0=10$~GeV/fm$^3$, 601 points; setup in Appendix~\ref{app:repro}). $y$: with fields; $\Delta_F$: fields on minus fields off; $\Delta_{\rm lin}$: linear
response to the same prescribed fields; prescr.: $Y-\eta$ of the separable solution. $\Delta_F$ and $\Delta_{\rm lin}$ in units of $10^{-6}$. The $1/\epsilon_0$ scaling is exact for the linear response $\Delta_{\rm lin}$ and holds for the nonlinear on/off difference $\Delta_F$ only in the weak-source limit.}
\label{tab:ivp}
\begin{tabular}{cccccc}\toprule
$\tau$ [fm] & $\eta$ & $y$ & $\Delta_F$ & $\Delta_{\rm lin}$ & prescr.\\\midrule
1 & 0.5 & 0.21116 & $-1.11$ & $-0.95$ & 0.21554\\
1 & 1 & 0.43056 & $-2.68$ & $-1.86$ & 0.42081\\
2 & 0.5 & 0.10555 & $-1.79$ & $-1.38$ & 0.10839\\
2 & 1 & 0.22721 & $-3.90$ & $-2.72$ & 0.21501\\
3 & 0.5 & 0.07205 & $-2.04$ & $-1.49$ & 0.07234\\
3 & 1 & 0.15755 & $-4.41$ & $-2.93$ & 0.14395\\\bottomrule
\end{tabular}
\end{table}

\paragraph{Relation to the linear analysis of Ref.~\cite{Kord:2019nko}.}
There,
\begin{multline}
\lambda-1=A_0\Big(\frac{\tau_0}{\tau}\Big)^{2/3}\\
+\sigma\tau_0\Big(\frac{\tau_0}{\tau}\Big)^{11/3}e^{-2\sigma\tau}\,\frac{\sinh2\eta\cosh2\eta}{\eta}\,H(\sigma\tau),
\end{multline}
where $H$ obeys a second-order equation sourced by $b_1^2/(2\epsilon_c)$. With
the field amplitude used there ($|b_1|=2.54\times10^{-4}$~GeV$^2/e$) and the solution regular at $\sigma\tau\to0$, $H(0)=-(270/(34/3))\,b_1^2/\epsilon_c$. The field-driven term at $(\tau_0,\eta=1)$ is then
$-3.65\,b_1^2/\epsilon_c$. With our conventions (physical field $b_1/e$, $\epsilon_c=10$~GeV/fm$^3$) this is $-3.3\times10^{-5}$; reading $b_1$ itself as the field gives $-3.1\times10^{-6}$,
and $\epsilon_c=1$~GeV/fm$^3$ multiplies both values by 10 (up to $-3.3\times10^{-4}$). The term is negative at $\eta>0$, like the field-driven part of the separable profile in Table~\ref{tab:ivp}. Its magnitude depends on this profile and on the unit reading, so it is not directly comparable to the realistic-field values of Table~\ref{tab:back}. The
magnitude of $\lambda$ displayed in Ref.~\cite{Kord:2019nko} is governed by the free constant $A_0$ and by the homogeneous solutions of the $H$ equation (indicial exponents $1$ and $17/3$), which the linear analysis leaves open.
The present initial-value formulation fixes them through $y(\tau_0)=\hat d(\tau_0)=0$ for the field-driven part.

\section{Electromagnetic observables: $\bar\Lambda$--$\Lambda$ polarization splitting and charge-odd directed flow}\label{sec:obs}
We now use the exact fields of Sec.~\ref{sec:gursoy} (RHIC Au+Au at $\sqrt{s_{NN}}=200$~GeV, $b=7$~fm) to estimate two charge-odd observables and to compare them with the separable profile of Ref.~\cite{HaddadiMoghaddam:2020ihi}. The comoving fields
at freeze-out are $e b_y=e\tilde B/\tau$ and $e e_x=e\tilde E/\tau$ at $x_\perp=0$. The freeze-out time follows from Bjorken cooling, $T=T_0(\tau_0/\tau)^{1/3}$, with $\epsilon_0=10$~GeV/fm$^3$ at $\tau_0=0.5$~fm and an ideal
QGP with $g=47.5$, which gives $T_0=0.265$~GeV and $\tau_{fo}=2.75,\,2.49,\,2.27$~fm for $T_{fo}=150,\,155,\,160$~MeV. Since transverse expansion and viscosity slow down the cooling, we also show the band
$\tau_{fo}=5$--$10$~fm. Unless stated otherwise, $T_{fo}=155$~MeV.

\paragraph*{Polarization splitting of $\Lambda$ and $\bar\Lambda$.} A magnetic field polarizes $\Lambda$ and $\bar\Lambda$ in opposite directions relative to the vorticity contribution. For primary hyperons in
local equilibrium \cite{Becattini:2016gvu,STAR:2023nvo},
\begin{equation}
\Delta P_H\equiv P_{\bar\Lambda}-P_\Lambda\simeq\frac{2|\mu_\Lambda|B}{T}=0.613\,\frac{eB}{m_pT},\label{eq:dP}
\end{equation}
with $\mu_\Lambda=-0.613\,\mu_N$. Thus $eB=10^{-4}$~GeV$^2$ ($B=1.69\times10^{12}$~T) gives $\Delta P_H=0.042\%$ at $T=155$~MeV. We take the freeze-out hypersurface at constant $\tau$ and convert space-time
rapidity to momentum rapidity with the thermal $\Lambda$ distribution, $\Delta P_H(y)=\langle\Delta P_H(\eta)\rangle_{y}$, with weight $p_Tm_T\cosh(y-\eta)\,e^{-m_T\cosh(y-\eta)/T}$. Feed-down from heavier
hyperons is not included; it changes the measured splitting relative to the primary one \cite{Becattini:2016gvu}.

\paragraph*{Charge-odd directed flow.} Following Refs.~\cite{Gursoy:2014aka,Gursoy:2018yai}, the fields give each quark species a drift velocity determined by force balance in the local rest frame,
$q(\bm e+\bm v\times\bm b)=\mu m\,\bm v$. For $\bm e=e_x\hat x$ and $\bm b=b_y\hat y$ this gives
\begin{equation}
v_x^{(q)}=\frac{q\,e_x/\mu m}{1+(q\,b_y/\mu m)^2},\qquad \mu m=\frac{\pi\sqrt{\lambda}}{2}T^2,\quad\lambda=6\pi,\label{eq:drift}
\end{equation}
where $e_x$ is the comoving field, so the Faraday and Hall (Lorentz) contributions are already combined. Positive hadrons are assigned the average drift of $u$ ($2e/3$) and $\bar d$ ($e/3$), and negative hadrons the
opposite one \cite{Gursoy:2014aka}. Linearizing the Cooper--Frye integral on the Bjorken hypersurface in the drift velocity gives
\begin{equation}
\Delta v_1(y)=-\frac{\int d\eta\,dp_T\,p_T^2\,w\,v_x(\eta)}{T\int d\eta\,dp_T\,p_T\,w},\label{eq:dv1}
\end{equation}
with $w=m_T\cosh(y-\eta)\,e^{-m_T\cosh(y-\eta)/T}$ and $\Delta v_1=v_1(h^+)-v_1(h^-)$. The overall minus sign implements the convention of STAR~\cite{STAR:2023jdd}, in which $v_1>0$ points along the deflection of the projectile spectators. Our geometry is: impact parameter along $x$, the nucleus moving in the $+z$ direction (projectile) centred at $x=-b/2$, so that $B_y>0$ at the centre and the
projectile spectators are deflected toward $-x$; positive $v_1$ therefore points along $-x$. We integrate over $0.2<p_T<2$~GeV for pions and $0.4<p_T<2$~GeV for protons. The slope $d\Delta v_1/dy$ is fitted over $|y|<0.8$, the range used in Ref.~\cite{STAR:2023jdd}. For $\mu m$ we use its value
at $T_{fo}$ (Ref.~\cite{Gursoy:2018yai} argues that the freeze-out value is the relevant one). In parentheses we also give the value with $T=255$~MeV, as in Ref.~\cite{Gursoy:2014aka}.

\begin{table*}
\caption{Comoving magnetic field at $\eta=0$, polarization splitting (\ref{eq:dP}) at $y=0$ and $y=3$, and slopes $d\Delta v_1/dy$ at midrapidity from Eqs.~(\ref{eq:drift}) and (\ref{eq:dv1}) for RHIC Au+Au at
200~GeV ($b=7$~fm, $T_{fo}=155$~MeV). The slopes use $\mu m(T_{fo})$; values in parentheses use $\mu m(255~\text{MeV})$. The first block is the Bjorken freeze-out time of the text. For comparison,
the STAR Collaboration measures $P_{\bar\Lambda}-P_\Lambda=-0.037\pm0.060\,(\text{stat})\,^{+0.078}_{-0.060}\,(\text{sys})\%$ (20--50\%; uncertainties of $P_\Lambda$ and $P_{\bar\Lambda}$ combined in quadrature) \cite{STAR:2018gyt}, and $\Delta(dv_1/dy)=(-1.89\pm0.35\pm0.09)\times10^{-3}$ for protons
in 50--80\% centrality \cite{STAR:2023jdd}.}\label{tab:obs}
\footnotesize
\begin{ruledtabular}
\begin{tabular}{llcccccc}
$\tau_{fo}$ (fm) & fields & $eB$ ($10^{-4}$~GeV$^2$) & $B$ ($10^{12}$~T) & $\Delta P_H(0)$ (\%) & $\Delta P_H(3)$ (\%) & $d\Delta v_1^{p}/dy$ ($10^{-4}$) & $d\Delta v_1^{\pi}/dy$ ($10^{-4}$)\\\colrule
2.5 & exact, const.\ $\sigma$ & 2.66 & 4.49 & 0.116 & 0.168 & -34.0 (-12.5) & -21.5 (-8.0)\\
 & exact, $\sigma(T)$ & 2.64 & 4.46 & 0.116 & 0.169 & -34.4 (-12.7) & -21.8 (-8.1)\\
 & static medium \cite{Gursoy:2014aka} & 2.65 & 4.48 & 0.116 & 0.171 & -35.3 (-13.1) & -22.4 (-8.3)\\
 & ansatz of Ref.~\cite{HaddadiMoghaddam:2020ihi} & 3.61 & 6.10 & 0.153 & 0.179 & 8.9 (3.3) & 5.7 (2.1)\\
\colrule
5.0 & exact, const.\ $\sigma$ & 0.71 & 1.20 & 0.031 & 0.097 & -9.8 (-3.6) & -6.5 (-2.4)\\
 & exact, $\sigma(T)$ & 0.68 & 1.15 & 0.030 & 0.097 & -10.3 (-3.8) & -6.8 (-2.5)\\
 & static medium \cite{Gursoy:2014aka} & 0.70 & 1.18 & 0.031 & 0.099 & -10.9 (-4.0) & -7.2 (-2.7)\\
 & ansatz of Ref.~\cite{HaddadiMoghaddam:2020ihi} & 1.80 & 3.04 & 0.076 & 0.082 & 2.2 (0.8) & 1.4 (0.5)\\
\colrule
10.0 & exact, const.\ $\sigma$ & 0.20 & 0.33 & 0.009 & 0.042 & -2.4 (-0.9) & -1.7 (-0.6)\\
 & exact, $\sigma(T)$ & 0.17 & 0.28 & 0.007 & 0.042 & -2.9 (-1.1) & -1.9 (-0.7)\\
 & static medium \cite{Gursoy:2014aka} & 0.18 & 0.30 & 0.008 & 0.043 & -3.2 (-1.2) & -2.2 (-0.8)\\
 & ansatz of Ref.~\cite{HaddadiMoghaddam:2020ihi} & 0.90 & 1.52 & 0.038 & 0.040 & 0.6 (0.2) & 0.4 (0.1)\\
\end{tabular}
\end{ruledtabular}
\end{table*}

\begin{figure*}
\includegraphics[width=0.85\textwidth]{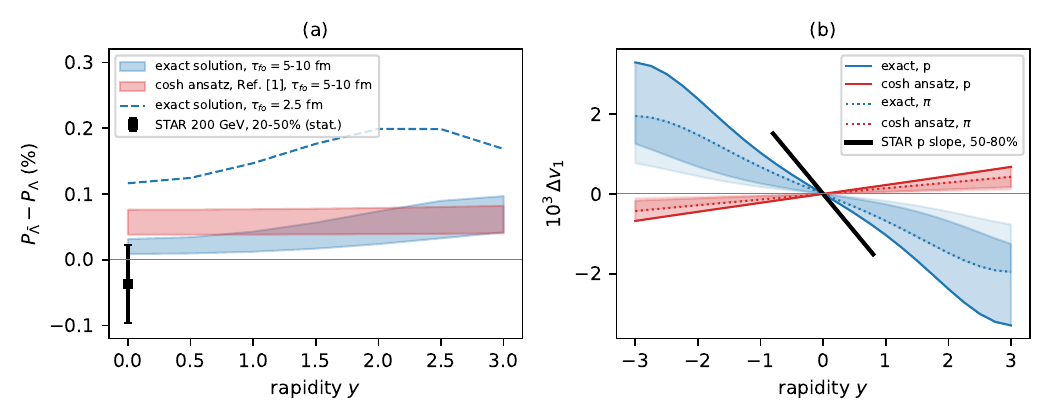}
\caption{Predictions for (a) the polarization splitting $P_{\bar\Lambda}-P_\Lambda$ versus rapidity for RHIC Au+Au at 200~GeV, from the exact solution (constant $\sigma$; the $\sigma(T)$ result is indistinguishable on this scale) and
from the cosh ansatz of Ref.~\cite{HaddadiMoghaddam:2020ihi}. The two sets of curves are two complete model setups, which differ in the initial field profile and in its evolution. Bands cover $\tau_{fo}=5$--$10$~fm; the dashed line is the Bjorken freeze-out time. The point is the STAR value at 200~GeV with its statistical uncertainty \cite{STAR:2018gyt}.
(b) Charge-odd directed flow $\Delta v_1(y)$ for protons (solid) and pions (dotted), bands over $\tau_{fo}=5$--$10$~fm, with $\mu m(T_{fo})$. The black line is the STAR proton slope in 50--80\% centrality
\cite{STAR:2023jdd}. Geometry: $\bm b\parallel\hat x$, projectile ($+z$) centred at $x=-b/2$, $B_y>0$ at the centre; $v_1>0$ along $-x$ (convention of Ref.~\cite{STAR:2023jdd}).}\label{fig:obs}
\end{figure*}

\paragraph*{Results.} Table~\ref{tab:obs} and Fig.~\ref{fig:obs} summarize the estimates. Three features stand out.

(i) \emph{Magnitude of the splitting.} At midrapidity the exact solution gives $eB(\tau_{fo})=(0.2$--$0.7)\times10^{-4}$~GeV$^2$ for $\tau_{fo}=5$--$10$~fm and $2.7\times10^{-4}$~GeV$^2$ ($4.5\times10^{12}$~T) at the
Bjorken freeze-out time. This corresponds to $\Delta P_H(0)\simeq0.01$--$0.03\%$ and $0.12\%$, respectively. Varying $T_{fo}$ between 150 and 160~MeV changes these values by about $\pm3\%$. The STAR Collaboration measures $P_\Lambda=0.277\pm0.040\,^{+0.039}_{-0.049}\%$ and
$P_{\bar\Lambda}=0.240\pm0.045\,^{+0.061}_{-0.045}\%$ in 20--50\% Au+Au collisions at 200~GeV \cite{STAR:2018gyt}, i.e.\ $P_{\bar\Lambda}-P_\Lambda=-0.037\pm0.060\,^{+0.078}_{-0.060}\%$ if the
uncertainties are combined in quadrature. For $\tau_{fo}=5$--$10$~fm our values lie $0.5$--$0.7\,\sigma$ (statistical and systematic) or $0.8$--$1.1\,\sigma$ (statistical only) above this value
and are compatible with it. At the Bjorken freeze-out time the value $0.116\%$ lies $1.6\,\sigma$ above it with uncorrelated systematics and $2.5\,\sigma$ with statistical uncertainties only (partially
correlated systematics would lie in between); this freeze-out time is therefore disfavored within the present estimate, before feed-down, which changes the primary splitting \cite{Becattini:2016gvu}.
All values are well below the 95\% confidence-level upper limits $P_{\bar\Lambda}-P_\Lambda<0.24\%$ and $0.35\%$ ($B<9.4\times10^{12}$~T and $1.4\times10^{13}$~T) obtained at
19.6 and 27~GeV \cite{STAR:2023nvo}. The exact solution, the $\sigma(T)$ solution and the static-medium fields of Ref.~\cite{Gursoy:2014aka} agree to within a few percent at $\eta=0$, consistent with the small
backreaction found in Sec.~\ref{sec:gursoy}.

(ii) \emph{Rapidity dependence.} Because $c(\tau,\eta)$ grows with $|\eta|$ and this growth persists at late times (Fig.~\ref{fig:c}), the exact solution predicts a splitting that increases with rapidity,
$\Delta P_H(3)/\Delta P_H(0)\simeq3.1$ at $\tau_{fo}=5$~fm and $4.8$ at $10$~fm. The profile $c\propto\cosh(0.1\eta)$ of Ref.~\cite{HaddadiMoghaddam:2020ihi} gives a nearly flat splitting for $\tau_{fo}=5$--$10$~fm (ratio $1.05$--$1.08$; $1.17$ at $\tau_{fo}=2.5$~fm). A rapidity-differential measurement of
$P_{\bar\Lambda}-P_\Lambda$, for example with forward detectors, would therefore discriminate between the two complete model setups. These setups differ in the initial field profile and in its evolution, so Fig.~\ref{fig:obs} compares the setups as a whole rather than isolating the effect of the field evolution. At the Bjorken freeze-out time the ratio is only $1.45$.
We tested the robustness of the ratio. Changing the periodic box from $L=8$ to $24$ (fixed $\Delta\eta$) leaves it unchanged to four digits, because the fields are negligible near the box edges.
Switching the conductivity off at forward rapidity, $\sigma(\eta)=\sigma/[1+e^{(|\eta|-\eta_{\max})/0.2}]$ with $\eta_{\max}=2,3,4$ (in the evolution; the initial fields unchanged), gives
$3.04$--$3.14$ at $\tau_{fo}=5$~fm and $4.60$--$5.18$ at $10$~fm, compared with $3.08$ and $4.81$ for uniform $\sigma$. The growth is thus a property of the initial rapidity profile and its light-cone
propagation rather than of the conductivity at large $|\eta|$. It remains sensitive to the initial-field model at forward rapidity. In addition, at $y\approx3$ differences in the baryon chemical potential, in
feed-down from resonances and in the $\Lambda$ and $\bar\Lambda$ reconstruction efficiencies can modify the measured splitting and must be controlled in a comparison.

(iii) \emph{Directed flow.} The comoving electric field of the exact solution points along $+x$ for $\eta>0$. Positive charges then drift toward the target side, giving a negative slope,
$d\Delta v_1^p/dy=-(2.4$--$9.8)\times10^{-4}$ for $\tau_{fo}=5$--$10$~fm and $-3.4\times10^{-3}$ at the Bjorken freeze-out time; values with $\mu m(255~\text{MeV})$ are smaller by a factor 2.7. The magnitude thus varies by a factor of about 14 with $\tau_{fo}$ and 2.7 with
the temperature in $\mu m$; only the sign is robust. The sign also depends on the orientation convention stated above (projectile at $x=-b/2$). The sign agrees with
the STAR proton measurement in peripheral collisions (an agreement in sign, not a quantitative comparison), which is interpreted as dominance of the Faraday and Coulomb fields over the Hall field \cite{STAR:2023jdd}. The magnitude of the measured value lies within the range of our estimates, but since this range spans a factor of about 14 because of the choice of $\tau_{fo}$, this is a weak constraint on the magnitude. A quantitative
comparison requires the centrality of the data (50--80\%, i.e.\ larger $b$ than used here), transverse flow, the Coulomb field of the participant charge and the contribution of transported quarks, which STAR identifies
as the source of positive splitting in central collisions \cite{STAR:2023jdd}. The $\Delta v_1$ magnitude grows with $|y|$ up to $|y|\approx3$ [Fig.~\ref{fig:obs}(b)], again reflecting the growth of $c(\tau,\eta)$.
Protons have a steeper slope than pions (ratio $\approx1.5$) in this thermal estimate. Within the separable solution of Ref.~\cite{HaddadiMoghaddam:2020ihi}, $e_x=-c'/(\sigma\tau^2)$ is opposite to $c'$ and gives a small positive slope. The exact solution
shows why the two differ: at RHIC freeze-out $\sigma\tau_{fo}=0.06$--$0.23$, so the electric field still carries its Faraday-induced initial value. The attractor (\ref{eq:attractor}) is reached only for
$\tau\gg1/\sigma\approx43$~fm. The profile of Ref.~\cite{HaddadiMoghaddam:2020ihi} thus describes the strongly conducting, late-time regime, and the exact solution provides the interpolation needed at freeze-out.

We have not evaluated the charm sector. The STAR $D^0$ measurement gives $\Delta(dv_1/dy)=-0.011\pm0.034\pm0.020$ \cite{STAR:2019clv}, consistent with zero. The ALICE measurement in Pb--Pb at 5.02~TeV gives
$d\Delta v_1/d\eta=(1.68\pm0.49\pm0.41)\times10^{-4}$ for charged hadrons and $(4.9\pm1.7\pm0.6)\times10^{-1}$ for $D^0$ in 10--40\% centrality \cite{ALICE:2019sgg}. Both require heavy-quark transport and, for ALICE,
fields at a higher energy than the LHC parameters used here, which we leave for future work.

\section{Discussion and outlook}\label{sec:discussion}
We have presented the general exact solution of the resistive Maxwell equations on a Bjorken background, which extends and generalizes the separable RRMHD solution of Ref.~\cite{HaddadiMoghaddam:2020ihi} and the integer modes of Ref.~\cite{Kord:2019nko}.
At late times the fields take the same leading-term form as in Ref.~\cite{HaddadiMoghaddam:2020ihi}, but the rapidity profile is fixed by the initial conditions; the Maxwell solution of Ref.~\cite{HaddadiMoghaddam:2020ihi} remains exact on its own accelerating background. The solution is valid for arbitrary rapidity profiles, has closed-form coefficients and a closed-form late-time attractor, and extends to $\sigma\propto\tau^{-a}$. This turns the
free function $c(\eta)$ of the separable solution into a quantity computable from the initial fields. With realistic initial fields \cite{Gursoy:2014aka}, the field-driven longitudinal acceleration is
$\lambda-1\sim10^{-6}$--$10^{-5}$, whereas the larger rapidity deviation $Y-\eta$ of the separable family comes mainly from the initial fluid state. Compared with the exact Maxwell solutions of Ref.~\cite{Francao:2026zed},
which treat fluid-carried charges without Ohmic conductivity in the analytic construction, the present solutions cover the Ohmic, rapidity-dependent sector. The two constructions can be combined.

The analytic fields are convenient benchmarks for RRMHD codes \cite{Nakamura:2022wqr,Panda:2026lgj,Inghirami:2016iru}, because they test non-trivial rapidity dependence and the approach to the attractor.
Phenomenologically, Sec.~\ref{sec:obs} shows that the exact fields give a midrapidity polarization splitting $P_{\bar\Lambda}-P_\Lambda\simeq0.01$--$0.03\%$ for $\tau_{fo}=5$--$10$~fm, compatible with STAR~\cite{STAR:2018gyt}
($0.12\%$ at the Bjorken freeze-out time, $1.6$--$2.5\,\sigma$ above the STAR value~\cite{STAR:2018gyt}), and a
charge-odd directed-flow slope whose sign (but not yet its magnitude) agrees with the STAR proton data in peripheral collisions \cite{STAR:2023jdd}. Both quantities grow with rapidity (for $\tau_{fo}=5$--$10$~fm by a factor of 3--5 for the splitting between $y=0$ and $3$),
whereas the separable cosh profile of Ref.~\cite{HaddadiMoghaddam:2020ihi} gives an almost flat splitting. Rapidity-differential measurements can therefore test the field profile. The same profiles also enter estimates of the chiral magnetic
effect \cite{Kharzeev:2007jp} and of Coulomb-field effects \cite{Gursoy:2018yai,Panda:2026lgj}. Natural extensions are transverse dependence (where Bessel functions of imaginary order appear
\cite{Dash:2023kvr}), sources inside the domain, event-by-event fields \cite{Deng:2012pc}, second-order resistive dissipative MHD, and (3+1)D simulations.

\paragraph*{Limitations.} The fields are evaluated at $x_\perp=0$ and treated as transversely uniform; approach (A) omits sources inside the domain; the field model of Ref.~\cite{Gursoy:2014aka} assumes a
static medium; $\epsilon_0$ is a parameter (results scale as $1/\epsilon_0$). The observable estimates of Sec.~\ref{sec:obs} neglect transverse flow, feed-down, the temperature dependence of $\mu m$,
the participant Coulomb field and transported quarks, and use a constant-$\tau$ freeze-out.

\begin{acknowledgments}
The author thanks the developers of the open-source scientific Python ecosystem (NumPy, SciPy, mpmath, Matplotlib) used in this work. AI assistants were used to help develop and check the numerical code, to re-derive and check analytic results, to check the numerical consistency of the text, and to help draft and edit the text. The author verified all results and takes full responsibility for the content of this article.
\end{acknowledgments}

\paragraph*{Data availability.} The numerical codes and data underlying this article are available from the author upon reasonable request.

\appendix
\section{Numerical checks}\label{app:numerics}
\textit{Wronskian.} Equation~(\ref{eq:wronskian}) was checked at $k=0.3,1.7$ and $x=0.01,0.5,3$ with 30-digit arithmetic (relative deviation $<10^{-30}$).
\textit{Kummer vs.\ direct integration.} For a spectator-like initial profile with 256 Fourier modes on $\eta\in[-12,12)$, Eq.~(\ref{eq:kummer}) agrees with per-mode ODE integration to $\le9.4\times10^{-13}$ and
with the pseudo-spectral method of lines to $\le1.0\times10^{-9}$ for $\tau\le10$~fm. $\tau b_y$ at $\tau=2\times10^4$~fm agrees with Eq.~(\ref{eq:cinf}) to $2.9\times10^{-4}$. For the realistic fields the
agreement at $\tau=3$~fm is $3.5\times10^{-9}$ (RHIC) and $3.4\times10^{-9}$ (LHC); for $\sigma(\tau)$ it is $\le3.6\times10^{-9}$.
\textit{Linear response.} Relative to a reference run ($N=1024$, $L=16$, $\text{rtol}=10^{-12}$), $y(\tau=3~\text{fm})$ with realistic fields deviates by $4.9\times10^{-8}$ ($N=128$), $1.2\times10^{-8}$ ($N=256$,
production) and $2.3\times10^{-10}$ ($N=512$). Doubling the number of time nodes in approach (B) and refining the source integration changes $y(\tau=3~\text{fm})$ by $\le2.4\times10^{-3}$ (relative to $\max|y|$). Halving the
rapidity step of the participant integral changes the initial fields by $\le2.5\times10^{-3}$.
\textit{Nonlinear evolution.} Second-order central differences in the interior and second-order one-sided differences at the $\eta$ edges. As a refined estimate of the grid dependence, between 301 and 601 points on $\eta\in[-3,3]$ the values of $y$ change by up to $\approx8\times10^{-6}$ at the points of Table~\ref{tab:ivp} ($\eta=0.5$ and $1$, $\tau=1,2,3$~fm) and by up to $\approx6\times10^{-5}$ over the full domain, for the runs with and without fields. The on/off difference $\Delta_F$ at the points of Table~\ref{tab:ivp} agrees to $\sim10^{-9}$ for $\epsilon_0=10$~GeV/fm$^3$; over the full domain it agrees to $\approx3\times10^{-7}$ for $\epsilon_0=10$~GeV/fm$^3$ and to $\approx3\times10^{-6}$ for $\epsilon_0=1$~GeV/fm$^3$. \textit{Marching orders.} 33 points ($\tau=1,2,3$~fm, $\eta=0,0.1,\dots,1$), integrated with rtol $10^{-11}$; the Cauchy reference uses 601 points.
\textit{Observables.} The robustness tests of Sec.~\ref{sec:obs} solve Eq.~(\ref{eq:maxB}) with a pseudo-spectral method of lines (rtol $10^{-10}$); with uniform $\sigma$ they reproduce the Kummer-based fields.

\section{Initial data and numerical setup of the nonlinear Cauchy evolution (Table~\ref{tab:ivp})}\label{app:repro}
This appendix specifies the setup of the nonlinear fluid evolution with prescribed field sources reported in Table~\ref{tab:ivp}, so that the small on/off difference $\Delta_F$ can be reproduced.

\textit{Equations and prescribed fields.} The full nonlinear ideal-fluid equations (\ref{eq:eq1})--(\ref{eq:eq2}) are evolved for $\epsilon(\tau,\eta)$ and $y=Y-\eta$, with $\kappa=1/3$. The magnetic field of Ref.~\cite{HaddadiMoghaddam:2020ihi} is kept as a prescribed external field, $h=c(\eta)/\tau$ with $c(\eta)=c_0\cosh(\alpha\eta)$, $\alpha=0.1$, $\sigma=0.023$~fm$^{-1}$ and $\tau_0=0.5$~fm, and the comoving fields are evaluated with the actual $y$: $e_x=-h\sinh y$, $b_y=h\cosh y$. With the reading of Sec.~\ref{sec:setup}, $e\,c_0/\tau_0=0.0018$~GeV$^2$, so that $c_0=\tau_0\times0.0018~\text{GeV}^2/e$ in the Heaviside--Lorentz units in which the sources of Eqs.~(\ref{eq:eq1})--(\ref{eq:eq2}) are written. This is the code normalization used in the numerical setup. It differs from the value $c_0=9.0\times10^{-4}$~GeV$^2$fm quoted in Sec.~\ref{sec:setup} by the factor $e=0.3028$, because the latter is expressed in the units of $c=\tau\,e b_y$, whereas the sources of Eqs.~(\ref{eq:eq1})--(\ref{eq:eq2}) use the field without the factor $e$. The numbers of Table~\ref{tab:ivp} and of this appendix use the code normalization. We use $\epsilon_0=10$~GeV/fm$^3$.

\textit{Initial profiles.} The initial rapidity shift is the separable one,
\begin{equation}
y(\tau_0,\eta)=Y(\tau_0,\eta)-\eta=\sinh^{-1}\!\left[\frac{\alpha\tanh(\alpha\eta)}{\sigma\tau_0}\right],
\end{equation}
and the initial energy density $\epsilon(\tau_0,\eta)$ is the even solution, with $\epsilon(\tau_0,0)=\epsilon_0$, of the $\eta$-equation in Eq.~(\ref{eq:eqe}) for this profile,
\begin{equation}
\partial_\eta\epsilon=q_0+q_1\,\epsilon,
\end{equation}
with
{\footnotesize
\begin{align}
q_0&=-\frac{\alpha c_0^2\left(4\alpha^2\sinh^2(\alpha\eta)+3\sigma^2\tau_0^2\cosh^2(\alpha\eta)\right)\sinh(\alpha\eta)}{\sigma^2\tau_0^4\cosh(\alpha\eta)},\label{eq:q0}\\
q_1&=\frac{4\alpha\,\mathcal{N}(\eta)\,\sinh(\alpha\eta)}{3\sigma^2\tau_0^2\,\mathcal{D}(\eta)\,\cosh^3(\alpha\eta)},\nonumber\\
\mathcal{N}(\eta)&=\sigma^2\tau_0^2\cosh^3(\alpha\eta)-2\alpha^2\nonumber\\
&\quad\times\sqrt{\alpha^2\sinh^2(\alpha\eta)+\sigma^2\tau_0^2\cosh^2(\alpha\eta)},\nonumber\\
\mathcal{D}(\eta)&=\sqrt{\alpha^2\sinh^2(\alpha\eta)+\sigma^2\tau_0^2\cosh^2(\alpha\eta)}.
\end{align}
}
It is computed by integrating this equation from $\eta=0$ to $\eta=L$ with an eighth-order Runge--Kutta method (relative tolerance $10^{-10}$) and reflecting the result to $\eta<0$. The same initial data are used for the runs with and without fields.

\textit{Grid, boundary treatment and time stepping.} The grid is uniform on $\eta\in[-L,L]$ with $L=3$ and $N=301$ or $601$ points, including both endpoints. The $\eta$ derivatives are second-order central differences in the interior; at the two endpoints, where no value outside the domain is available, they are the second-order one-sided differences, so no boundary condition is imposed. The enlarged-domain runs of Table~\ref{tab:robust}, in which the $\eta$ edges are moved outward to $|\eta|=3.5$ and $3.65$, change $\Delta_F$ and $y$ at the points of Table~\ref{tab:ivp} by at most $2\times10^{-11}$, which shows that the treatment of the edges does not affect the results. The time variable is $s=\ln\tau$, and the system is integrated from $\tau_0$ to $3$~fm with the adaptive eighth-order Dormand--Prince method (relative tolerance $10^{-9}$, absolute tolerance $10^{-12}$). In the baseline run with fields, the adaptive integrator takes 31 accepted steps, with steps in $s$ between $0.025$ and $0.078$.

\textit{Field source on and off.} In the run with fields, the source terms $\gamma^{-1}\tau\sigma e_x^2$ and $\gamma^{-1}\tau\sigma e_x b_y$ of Eqs.~(\ref{eq:eq1})--(\ref{eq:eq2}) are kept at all $\tau$. In the run without fields, both source terms are set to zero for $\tau>\tau_0$, while the initial data, including the initial rapidity shift, are unchanged. $\Delta_F$ is $y$ with fields minus $y$ without fields at the same grid point.

\textit{Robustness.} Table~\ref{tab:robust} lists $\Delta_F$ for the baseline run and for larger $\eta$ domains at the same spacing $\Delta\eta=0.01$, and for smaller time steps. For the time-step test the largest accepted step of the baseline run, $H=0.078$ in $s$, was halved and quartered by limiting the step size. The domains $[-4,4]$ and $[-5,5]$ cannot be used with these initial data, because the initial profile $\epsilon(\tau_0,\eta)$ obtained from the $\eta$-equation becomes negative beyond $|\eta|\simeq3.68$; we therefore use $[-3.5,3.5]$ and $[-3.65,3.65]$. When the $\eta$ domain is enlarged or the time step is reduced, $\Delta_F$ at the six points of Table~\ref{tab:ivp}, and the values of $y$ with fields, differ from the baseline by at most $2\times10^{-11}$. With 301 points on the same domain, $\Delta_F$ at these points differs by at most $2\times10^{-10}$.
\begin{table}[!b]\centering\footnotesize
\caption{Robustness of $\Delta_F$ (fields on minus fields off, in units of $10^{-6}$, $\epsilon_0=10$~GeV/fm$^3$) at $\eta=1$. Baseline: $\eta\in[-3,3]$, 601 points, adaptive time stepping.}
\label{tab:robust}
\begin{tabular}{lccc}\toprule
run & $\tau=1$~fm & $\tau=2$~fm & $\tau=3$~fm\\\midrule
baseline & $-2.67733$ & $-3.90087$ & $-4.40853$\\
301 points, $[-3,3]$ & $-2.67730$ & $-3.90097$ & $-4.40873$\\
$[-3.5,3.5]$, 701 points & $-2.67733$ & $-3.90087$ & $-4.40853$\\
$[-3.65,3.65]$, 731 points & $-2.67733$ & $-3.90089$ & $-4.40854$\\
max.\ step $H/2$ & $-2.67733$ & $-3.90087$ & $-4.40853$\\
max.\ step $H/4$ & $-2.67733$ & $-3.90087$ & $-4.40853$\\\bottomrule
\end{tabular}
\end{table}

\bibliography{refs}

\begin{thebibliography}{36}%
\makeatletter
\providecommand \@ifxundefined [1]{%
 \@ifx{#1\undefined}
}%
\providecommand \@ifnum [1]{%
 \ifnum #1\expandafter \@firstoftwo
 \else \expandafter \@secondoftwo
 \fi
}%
\providecommand \@ifx [1]{%
 \ifx #1\expandafter \@firstoftwo
 \else \expandafter \@secondoftwo
 \fi
}%
\providecommand \natexlab [1]{#1}%
\providecommand \enquote  [1]{``#1''}%
\providecommand \bibnamefont  [1]{#1}%
\providecommand \bibfnamefont [1]{#1}%
\providecommand \citenamefont [1]{#1}%
\providecommand \href@noop [0]{\@secondoftwo}%
\providecommand \href [0]{\begingroup \@sanitize@url \@href}%
\providecommand \@href[1]{\@@startlink{#1}\@@href}%
\providecommand \@@href[1]{\endgroup#1\@@endlink}%
\providecommand \@sanitize@url [0]{\catcode `\\12\catcode `\$12\catcode
  `\&12\catcode `\#12\catcode `\^12\catcode `\_12\catcode `\%12\relax}%
\providecommand \@@startlink[1]{}%
\providecommand \@@endlink[0]{}%
\providecommand \url  [0]{\begingroup\@sanitize@url \@url }%
\providecommand \@url [1]{\endgroup\@href {#1}{\urlprefix }}%
\providecommand \urlprefix  [0]{URL }%
\providecommand \Eprint [0]{\href }%
\providecommand \doibase [0]{https://doi.org/}%
\providecommand \selectlanguage [0]{\@gobble}%
\providecommand \bibinfo  [0]{\@secondoftwo}%
\providecommand \bibfield  [0]{\@secondoftwo}%
\providecommand \translation [1]{[#1]}%
\providecommand \BibitemOpen [0]{}%
\providecommand \bibitemStop [0]{}%
\providecommand \bibitemNoStop [0]{.\EOS\space}%
\providecommand \EOS [0]{\spacefactor3000\relax}%
\providecommand \BibitemShut  [1]{\csname bibitem#1\endcsname}%
\let\auto@bib@innerbib\@empty
\bibitem [{\citenamefont {Haddadi~Moghaddam}\ \emph
  {et~al.}(2020{\natexlab{a}})\citenamefont {Haddadi~Moghaddam}, \citenamefont
  {Alberico}, \citenamefont {She}, \citenamefont {Kord},\ and\ \citenamefont
  {Azadegan}}]{HaddadiMoghaddam:2020ihi}%
  \BibitemOpen
  \bibfield  {author} {\bibinfo {author} {\bibfnamefont {M.}~\bibnamefont
  {Haddadi~Moghaddam}}, \bibinfo {author} {\bibfnamefont {W.~M.}\ \bibnamefont
  {Alberico}}, \bibinfo {author} {\bibfnamefont {D.}~\bibnamefont {She}},
  \bibinfo {author} {\bibfnamefont {A.~F.}\ \bibnamefont {Kord}},\ and\
  \bibinfo {author} {\bibfnamefont {B.}~\bibnamefont {Azadegan}},\ }\bibfield
  {title} {\bibinfo {title} {{Accelerating longitudinal expansion of resistive
  relativistic magnetohydrodynamics in heavy ion collisions}},\ }\href
  {https://doi.org/10.1103/PhysRevD.102.014017} {\bibfield  {journal} {\bibinfo
   {journal} {Phys. Rev. D}\ }\textbf {\bibinfo {volume} {102}},\ \bibinfo
  {pages} {014017} (\bibinfo {year} {2020}{\natexlab{a}})},\ \Eprint
  {https://arxiv.org/abs/2002.09752} {arXiv:2002.09752 [nucl-th]} \BibitemShut
  {NoStop}%
\bibitem [{\citenamefont {Kord}\ \emph {et~al.}(2022)\citenamefont {Kord},
  \citenamefont {Ghaani},\ and\ \citenamefont {Moghaddam}}]{Kord:2019nko}%
  \BibitemOpen
  \bibfield  {author} {\bibinfo {author} {\bibfnamefont {A.~F.}\ \bibnamefont
  {Kord}}, \bibinfo {author} {\bibfnamefont {A.}~\bibnamefont {Ghaani}},\ and\
  \bibinfo {author} {\bibfnamefont {M.~H.}\ \bibnamefont {Moghaddam}},\
  }\bibfield  {title} {\bibinfo {title} {{Analytical solution of
  magneto-hydrodynamics with acceleration effects of Bjorken expansion in
  heavy-ion collisions}},\ }\href
  {https://doi.org/10.1140/epjp/s13360-021-02006-6} {\bibfield  {journal}
  {\bibinfo  {journal} {Eur. Phys. J. Plus}\ }\textbf {\bibinfo {volume}
  {137}},\ \bibinfo {pages} {53} (\bibinfo {year} {2022})},\ \Eprint
  {https://arxiv.org/abs/1911.05455} {arXiv:1911.05455 [nucl-th]} \BibitemShut
  {NoStop}%
\bibitem [{\citenamefont {Gursoy}\ \emph {et~al.}(2014)\citenamefont {Gursoy},
  \citenamefont {Kharzeev},\ and\ \citenamefont {Rajagopal}}]{Gursoy:2014aka}%
  \BibitemOpen
  \bibfield  {author} {\bibinfo {author} {\bibfnamefont {U.}~\bibnamefont
  {Gursoy}}, \bibinfo {author} {\bibfnamefont {D.}~\bibnamefont {Kharzeev}},\
  and\ \bibinfo {author} {\bibfnamefont {K.}~\bibnamefont {Rajagopal}},\
  }\bibfield  {title} {\bibinfo {title} {{Magnetohydrodynamics, charged
  currents and directed flow in heavy ion collisions}},\ }\href
  {https://doi.org/10.1103/PhysRevC.89.054905} {\bibfield  {journal} {\bibinfo
  {journal} {Phys. Rev. C}\ }\textbf {\bibinfo {volume} {89}},\ \bibinfo
  {pages} {054905} (\bibinfo {year} {2014})},\ \Eprint
  {https://arxiv.org/abs/1401.3805} {arXiv:1401.3805 [hep-ph]} \BibitemShut
  {NoStop}%
\bibitem [{\citenamefont {G{\"u}rsoy}\ \emph {et~al.}(2018)\citenamefont
  {G{\"u}rsoy}, \citenamefont {Kharzeev}, \citenamefont {Marcus}, \citenamefont
  {Rajagopal},\ and\ \citenamefont {Shen}}]{Gursoy:2018yai}%
  \BibitemOpen
  \bibfield  {author} {\bibinfo {author} {\bibfnamefont {U.}~\bibnamefont
  {G{\"u}rsoy}}, \bibinfo {author} {\bibfnamefont {D.}~\bibnamefont
  {Kharzeev}}, \bibinfo {author} {\bibfnamefont {E.}~\bibnamefont {Marcus}},
  \bibinfo {author} {\bibfnamefont {K.}~\bibnamefont {Rajagopal}},\ and\
  \bibinfo {author} {\bibfnamefont {C.}~\bibnamefont {Shen}},\ }\bibfield
  {title} {\bibinfo {title} {{Charge-dependent Flow Induced by Magnetic and
  Electric Fields in Heavy Ion Collisions}},\ }\href
  {https://doi.org/10.1103/PhysRevC.98.055201} {\bibfield  {journal} {\bibinfo
  {journal} {Phys. Rev. C}\ }\textbf {\bibinfo {volume} {98}},\ \bibinfo
  {pages} {055201} (\bibinfo {year} {2018})},\ \Eprint
  {https://arxiv.org/abs/1806.05288} {arXiv:1806.05288 [hep-ph]} \BibitemShut
  {NoStop}%
\bibitem [{\citenamefont {Adam}\ \emph {et~al.}(2018)\citenamefont {Adam} \emph
  {et~al.}}]{STAR:2018gyt}%
  \BibitemOpen
  \bibfield  {author} {\bibinfo {author} {\bibfnamefont {J.}~\bibnamefont
  {Adam}} \emph {et~al.} (\bibinfo {collaboration} {STAR}),\ }\bibfield
  {title} {\bibinfo {title} {{Global polarization of $\Lambda$ hyperons in
  Au+Au collisions at $\sqrt{s_{_{NN}}}$ = 200 GeV}},\ }\href
  {https://doi.org/10.1103/PhysRevC.98.014910} {\bibfield  {journal} {\bibinfo
  {journal} {Phys. Rev. C}\ }\textbf {\bibinfo {volume} {98}},\ \bibinfo
  {pages} {014910} (\bibinfo {year} {2018})},\ \Eprint
  {https://arxiv.org/abs/1805.04400} {arXiv:1805.04400 [nucl-ex]} \BibitemShut
  {NoStop}%
\bibitem [{\citenamefont {Abdulhamid}\ \emph {et~al.}(2024)\citenamefont
  {Abdulhamid} \emph {et~al.}}]{STAR:2023jdd}%
  \BibitemOpen
  \bibfield  {author} {\bibinfo {author} {\bibfnamefont {M.~I.}\ \bibnamefont
  {Abdulhamid}} \emph {et~al.} (\bibinfo {collaboration} {STAR}),\ }\bibfield
  {title} {\bibinfo {title} {{Observation of the electromagnetic field effect
  via charge-dependent directed flow in heavy-ion collisions at the
  Relativistic Heavy Ion Collider}},\ }\href
  {https://doi.org/10.1103/PhysRevX.14.011028} {\bibfield  {journal} {\bibinfo
  {journal} {Phys. Rev. X}\ }\textbf {\bibinfo {volume} {14}},\ \bibinfo
  {pages} {011028} (\bibinfo {year} {2024})},\ \Eprint
  {https://arxiv.org/abs/2304.03430} {arXiv:2304.03430 [nucl-ex]} \BibitemShut
  {NoStop}%
\bibitem [{\citenamefont {Kharzeev}\ \emph {et~al.}(2008)\citenamefont
  {Kharzeev}, \citenamefont {McLerran},\ and\ \citenamefont
  {Warringa}}]{Kharzeev:2007jp}%
  \BibitemOpen
  \bibfield  {author} {\bibinfo {author} {\bibfnamefont {D.~E.}\ \bibnamefont
  {Kharzeev}}, \bibinfo {author} {\bibfnamefont {L.~D.}\ \bibnamefont
  {McLerran}},\ and\ \bibinfo {author} {\bibfnamefont {H.~J.}\ \bibnamefont
  {Warringa}},\ }\bibfield  {title} {\bibinfo {title} {{The Effects of
  topological charge change in heavy ion collisions: 'Event by event P and CP
  violation'}},\ }\href {https://doi.org/10.1016/j.nuclphysa.2008.02.298}
  {\bibfield  {journal} {\bibinfo  {journal} {Nucl. Phys. A}\ }\textbf
  {\bibinfo {volume} {803}},\ \bibinfo {pages} {227} (\bibinfo {year}
  {2008})},\ \Eprint {https://arxiv.org/abs/0711.0950} {arXiv:0711.0950
  [hep-ph]} \BibitemShut {NoStop}%
\bibitem [{\citenamefont {Skokov}\ \emph {et~al.}(2009)\citenamefont {Skokov},
  \citenamefont {Illarionov},\ and\ \citenamefont {Toneev}}]{Skokov:2009qp}%
  \BibitemOpen
  \bibfield  {author} {\bibinfo {author} {\bibfnamefont {V.}~\bibnamefont
  {Skokov}}, \bibinfo {author} {\bibfnamefont {A.~Y.}\ \bibnamefont
  {Illarionov}},\ and\ \bibinfo {author} {\bibfnamefont {V.}~\bibnamefont
  {Toneev}},\ }\bibfield  {title} {\bibinfo {title} {{Estimate of the magnetic
  field strength in heavy-ion collisions}},\ }\href
  {https://doi.org/10.1142/S0217751X09047570} {\bibfield  {journal} {\bibinfo
  {journal} {Int. J. Mod. Phys. A}\ }\textbf {\bibinfo {volume} {24}},\
  \bibinfo {pages} {5925} (\bibinfo {year} {2009})},\ \Eprint
  {https://arxiv.org/abs/0907.1396} {arXiv:0907.1396 [nucl-th]} \BibitemShut
  {NoStop}%
\bibitem [{\citenamefont {Deng}\ and\ \citenamefont
  {Huang}(2012)}]{Deng:2012pc}%
  \BibitemOpen
  \bibfield  {author} {\bibinfo {author} {\bibfnamefont {W.-T.}\ \bibnamefont
  {Deng}}\ and\ \bibinfo {author} {\bibfnamefont {X.-G.}\ \bibnamefont
  {Huang}},\ }\bibfield  {title} {\bibinfo {title} {{Event-by-event generation
  of electromagnetic fields in heavy-ion collisions}},\ }\href
  {https://doi.org/10.1103/PhysRevC.85.044907} {\bibfield  {journal} {\bibinfo
  {journal} {Phys. Rev. C}\ }\textbf {\bibinfo {volume} {85}},\ \bibinfo
  {pages} {044907} (\bibinfo {year} {2012})},\ \Eprint
  {https://arxiv.org/abs/1201.5108} {arXiv:1201.5108 [nucl-th]} \BibitemShut
  {NoStop}%
\bibitem [{\citenamefont {Tuchin}(2013{\natexlab{a}})}]{Tuchin:2013ie}%
  \BibitemOpen
  \bibfield  {author} {\bibinfo {author} {\bibfnamefont {K.}~\bibnamefont
  {Tuchin}},\ }\bibfield  {title} {\bibinfo {title} {{Particle production in
  strong electromagnetic fields in relativistic heavy-ion collisions}},\ }\href
  {https://doi.org/10.1155/2013/490495} {\bibfield  {journal} {\bibinfo
  {journal} {Adv. High Energy Phys.}\ }\textbf {\bibinfo {volume} {2013}},\
  \bibinfo {pages} {490495} (\bibinfo {year} {2013}{\natexlab{a}})},\ \Eprint
  {https://arxiv.org/abs/1301.0099} {arXiv:1301.0099 [hep-ph]} \BibitemShut
  {NoStop}%
\bibitem [{\citenamefont {Tuchin}(2013{\natexlab{b}})}]{Tuchin:2013apa}%
  \BibitemOpen
  \bibfield  {author} {\bibinfo {author} {\bibfnamefont {K.}~\bibnamefont
  {Tuchin}},\ }\bibfield  {title} {\bibinfo {title} {{Time and space dependence
  of the electromagnetic field in relativistic heavy-ion collisions}},\ }\href
  {https://doi.org/10.1103/PhysRevC.88.024911} {\bibfield  {journal} {\bibinfo
  {journal} {Phys. Rev. C}\ }\textbf {\bibinfo {volume} {88}},\ \bibinfo
  {pages} {024911} (\bibinfo {year} {2013}{\natexlab{b}})},\ \Eprint
  {https://arxiv.org/abs/1305.5806} {arXiv:1305.5806 [hep-ph]} \BibitemShut
  {NoStop}%
\bibitem [{\citenamefont {Tuchin}(2016)}]{Tuchin:2015oka}%
  \BibitemOpen
  \bibfield  {author} {\bibinfo {author} {\bibfnamefont {K.}~\bibnamefont
  {Tuchin}},\ }\bibfield  {title} {\bibinfo {title} {{Initial value problem for
  magnetic fields in heavy ion collisions}},\ }\href
  {https://doi.org/10.1103/PhysRevC.93.014905} {\bibfield  {journal} {\bibinfo
  {journal} {Phys. Rev. C}\ }\textbf {\bibinfo {volume} {93}},\ \bibinfo
  {pages} {014905} (\bibinfo {year} {2016})},\ \Eprint
  {https://arxiv.org/abs/1508.06925} {arXiv:1508.06925 [hep-ph]} \BibitemShut
  {NoStop}%
\bibitem [{\citenamefont {Li}\ \emph {et~al.}(2016)\citenamefont {Li},
  \citenamefont {Sheng},\ and\ \citenamefont {Wang}}]{Li:2016tel}%
  \BibitemOpen
  \bibfield  {author} {\bibinfo {author} {\bibfnamefont {H.}~\bibnamefont
  {Li}}, \bibinfo {author} {\bibfnamefont {X.-l.}\ \bibnamefont {Sheng}},\ and\
  \bibinfo {author} {\bibfnamefont {Q.}~\bibnamefont {Wang}},\ }\bibfield
  {title} {\bibinfo {title} {{Electromagnetic fields with electric and chiral
  magnetic conductivities in heavy ion collisions}},\ }\href
  {https://doi.org/10.1103/PhysRevC.94.044903} {\bibfield  {journal} {\bibinfo
  {journal} {Phys. Rev. C}\ }\textbf {\bibinfo {volume} {94}},\ \bibinfo
  {pages} {044903} (\bibinfo {year} {2016})},\ \Eprint
  {https://arxiv.org/abs/1602.02223} {arXiv:1602.02223 [nucl-th]} \BibitemShut
  {NoStop}%
\bibitem [{\citenamefont {Stewart}\ and\ \citenamefont
  {Tuchin}(2018)}]{Stewart:2017zsu}%
  \BibitemOpen
  \bibfield  {author} {\bibinfo {author} {\bibfnamefont {E.}~\bibnamefont
  {Stewart}}\ and\ \bibinfo {author} {\bibfnamefont {K.}~\bibnamefont
  {Tuchin}},\ }\bibfield  {title} {\bibinfo {title} {{Magnetic field in
  expanding quark-gluon plasma}},\ }\href
  {https://doi.org/10.1103/PhysRevC.97.044906} {\bibfield  {journal} {\bibinfo
  {journal} {Phys. Rev. C}\ }\textbf {\bibinfo {volume} {97}},\ \bibinfo
  {pages} {044906} (\bibinfo {year} {2018})},\ \Eprint
  {https://arxiv.org/abs/1710.08793} {arXiv:1710.08793 [nucl-th]} \BibitemShut
  {NoStop}%
\bibitem [{\citenamefont {Panda}\ \emph {et~al.}(2026)\citenamefont {Panda},
  \citenamefont {Meng}, \citenamefont {Pang},\ and\ \citenamefont
  {Wang}}]{Panda:2026lgj}%
  \BibitemOpen
  \bibfield  {author} {\bibinfo {author} {\bibfnamefont {A.~K.}\ \bibnamefont
  {Panda}}, \bibinfo {author} {\bibfnamefont {Z.}~\bibnamefont {Meng}},
  \bibinfo {author} {\bibfnamefont {L.-G.}\ \bibnamefont {Pang}},\ and\
  \bibinfo {author} {\bibfnamefont {X.-N.}\ \bibnamefont {Wang}},\ }\bibfield
  {title} {\bibinfo {title} {{Tracing Electromagnetic Response through Charge
  Splitting of Directed Flow in the Quark-Gluon Plasma}},\ }\href@noop {} {\
  (\bibinfo {year} {2026})},\ \Eprint {https://arxiv.org/abs/2610.38363}
  {arXiv:2610.38363 [hep-ph]} \BibitemShut {NoStop}%
\bibitem [{\citenamefont {Bjorken}(1983)}]{Bjorken:1982qr}%
  \BibitemOpen
  \bibfield  {author} {\bibinfo {author} {\bibfnamefont {J.~D.}\ \bibnamefont
  {Bjorken}},\ }\bibfield  {title} {\bibinfo {title} {{Highly Relativistic
  Nucleus-Nucleus Collisions: The Central Rapidity Region}},\ }\href
  {https://doi.org/10.1103/PhysRevD.27.140} {\bibfield  {journal} {\bibinfo
  {journal} {Phys. Rev. D}\ }\textbf {\bibinfo {volume} {27}},\ \bibinfo
  {pages} {140} (\bibinfo {year} {1983})}\BibitemShut {NoStop}%
\bibitem [{\citenamefont {Roy}\ \emph {et~al.}(2015)\citenamefont {Roy},
  \citenamefont {Pu}, \citenamefont {Rezzolla},\ and\ \citenamefont
  {Rischke}}]{Roy:2015kma}%
  \BibitemOpen
  \bibfield  {author} {\bibinfo {author} {\bibfnamefont {V.}~\bibnamefont
  {Roy}}, \bibinfo {author} {\bibfnamefont {S.}~\bibnamefont {Pu}}, \bibinfo
  {author} {\bibfnamefont {L.}~\bibnamefont {Rezzolla}},\ and\ \bibinfo
  {author} {\bibfnamefont {D.}~\bibnamefont {Rischke}},\ }\bibfield  {title}
  {\bibinfo {title} {{Analytic Bjorken flow in one-dimensional relativistic
  magnetohydrodynamics}},\ }\href
  {https://doi.org/10.1016/j.physletb.2015.08.046} {\bibfield  {journal}
  {\bibinfo  {journal} {Phys. Lett. B}\ }\textbf {\bibinfo {volume} {750}},\
  \bibinfo {pages} {45} (\bibinfo {year} {2015})},\ \Eprint
  {https://arxiv.org/abs/1506.06620} {arXiv:1506.06620 [nucl-th]} \BibitemShut
  {NoStop}%
\bibitem [{\citenamefont {Pu}\ \emph {et~al.}(2016)\citenamefont {Pu},
  \citenamefont {Roy}, \citenamefont {Rezzolla},\ and\ \citenamefont
  {Rischke}}]{Pu:2016ayh}%
  \BibitemOpen
  \bibfield  {author} {\bibinfo {author} {\bibfnamefont {S.}~\bibnamefont
  {Pu}}, \bibinfo {author} {\bibfnamefont {V.}~\bibnamefont {Roy}}, \bibinfo
  {author} {\bibfnamefont {L.}~\bibnamefont {Rezzolla}},\ and\ \bibinfo
  {author} {\bibfnamefont {D.~H.}\ \bibnamefont {Rischke}},\ }\bibfield
  {title} {\bibinfo {title} {{Bjorken flow in one-dimensional relativistic
  magnetohydrodynamics with magnetization}},\ }\href
  {https://doi.org/10.1103/PhysRevD.93.074022} {\bibfield  {journal} {\bibinfo
  {journal} {Phys. Rev. D}\ }\textbf {\bibinfo {volume} {93}},\ \bibinfo
  {pages} {074022} (\bibinfo {year} {2016})},\ \Eprint
  {https://arxiv.org/abs/1602.04953} {arXiv:1602.04953 [nucl-th]} \BibitemShut
  {NoStop}%
\bibitem [{\citenamefont {Siddique}\ \emph {et~al.}(2019)\citenamefont
  {Siddique}, \citenamefont {Wang}, \citenamefont {Pu},\ and\ \citenamefont
  {Wang}}]{Siddique:2019gqh}%
  \BibitemOpen
  \bibfield  {author} {\bibinfo {author} {\bibfnamefont {I.}~\bibnamefont
  {Siddique}}, \bibinfo {author} {\bibfnamefont {R.-j.}\ \bibnamefont {Wang}},
  \bibinfo {author} {\bibfnamefont {S.}~\bibnamefont {Pu}},\ and\ \bibinfo
  {author} {\bibfnamefont {Q.}~\bibnamefont {Wang}},\ }\bibfield  {title}
  {\bibinfo {title} {{Anomalous magnetohydrodynamics with longitudinal boost
  invariance and chiral magnetic effect}},\ }\href
  {https://doi.org/10.1103/PhysRevD.99.114029} {\bibfield  {journal} {\bibinfo
  {journal} {Phys. Rev. D}\ }\textbf {\bibinfo {volume} {99}},\ \bibinfo
  {pages} {114029} (\bibinfo {year} {2019})},\ \Eprint
  {https://arxiv.org/abs/1904.01807} {arXiv:1904.01807 [hep-ph]} \BibitemShut
  {NoStop}%
\bibitem [{\citenamefont {She}\ \emph {et~al.}(2019)\citenamefont {She},
  \citenamefont {Jiang}, \citenamefont {Hou},\ and\ \citenamefont
  {Yang}}]{She:2019wdt}%
  \BibitemOpen
  \bibfield  {author} {\bibinfo {author} {\bibfnamefont {D.}~\bibnamefont
  {She}}, \bibinfo {author} {\bibfnamefont {Z.~F.}\ \bibnamefont {Jiang}},
  \bibinfo {author} {\bibfnamefont {D.}~\bibnamefont {Hou}},\ and\ \bibinfo
  {author} {\bibfnamefont {C.~B.}\ \bibnamefont {Yang}},\ }\bibfield  {title}
  {\bibinfo {title} {{1+1 dimensional relativistic magnetohydrodynamics with
  longitudinal acceleration}},\ }\href
  {https://doi.org/10.1103/PhysRevD.100.116014} {\bibfield  {journal} {\bibinfo
   {journal} {Phys. Rev. D}\ }\textbf {\bibinfo {volume} {100}},\ \bibinfo
  {pages} {116014} (\bibinfo {year} {2019})},\ \Eprint
  {https://arxiv.org/abs/1907.01250} {arXiv:1907.01250 [hep-ph]} \BibitemShut
  {NoStop}%
\bibitem [{\citenamefont {Liu}\ and\ \citenamefont
  {Jiang}(2026)}]{Liu:2026cvf}%
  \BibitemOpen
  \bibfield  {author} {\bibinfo {author} {\bibfnamefont {S.}~\bibnamefont
  {Liu}}\ and\ \bibinfo {author} {\bibfnamefont {Z.-F.}\ \bibnamefont
  {Jiang}},\ }\bibfield  {title} {\bibinfo {title} {{1+1 dimensional
  relativistic viscous magnetohydrodynamics with self-consistent longitudinal
  acceleration}},\ }\href@noop {} {\  (\bibinfo {year} {2026})},\ \Eprint
  {https://arxiv.org/abs/2611.30831} {arXiv:2611.30831 [nucl-th]} \BibitemShut
  {NoStop}%
\bibitem [{\citenamefont {Moghaddam}\ \emph {et~al.}(2018)\citenamefont
  {Moghaddam}, \citenamefont {Azadegan}, \citenamefont {Kord},\ and\
  \citenamefont {Alberico}}]{Moghaddam:2017myy}%
  \BibitemOpen
  \bibfield  {author} {\bibinfo {author} {\bibfnamefont {M.~H.}\ \bibnamefont
  {Moghaddam}}, \bibinfo {author} {\bibfnamefont {B.}~\bibnamefont {Azadegan}},
  \bibinfo {author} {\bibfnamefont {A.~F.}\ \bibnamefont {Kord}},\ and\
  \bibinfo {author} {\bibfnamefont {W.~M.}\ \bibnamefont {Alberico}},\
  }\bibfield  {title} {\bibinfo {title} {{Non-relativistic approximate
  numerical ideal-magneto-hydrodynamics of (1+1D) transverse flow in Bjorken
  scenario}},\ }\href {https://doi.org/10.1140/epjc/s10052-018-5708-1}
  {\bibfield  {journal} {\bibinfo  {journal} {Eur. Phys. J. C}\ }\textbf
  {\bibinfo {volume} {78}},\ \bibinfo {pages} {255} (\bibinfo {year} {2018})},\
  \Eprint {https://arxiv.org/abs/1705.08192} {arXiv:1705.08192 [hep-ph]}
  \BibitemShut {NoStop}%
\bibitem [{\citenamefont {Haddadi~Moghaddam}\ \emph {et~al.}(2019)\citenamefont
  {Haddadi~Moghaddam}, \citenamefont {Azadegan}, \citenamefont {Kord},\ and\
  \citenamefont {Alberico}}]{HaddadiMoghaddam:2017hzd}%
  \BibitemOpen
  \bibfield  {author} {\bibinfo {author} {\bibfnamefont {M.}~\bibnamefont
  {Haddadi~Moghaddam}}, \bibinfo {author} {\bibfnamefont {B.}~\bibnamefont
  {Azadegan}}, \bibinfo {author} {\bibfnamefont {A.~F.}\ \bibnamefont {Kord}},\
  and\ \bibinfo {author} {\bibfnamefont {W.~M.}\ \bibnamefont {Alberico}},\
  }\bibfield  {title} {\bibinfo {title} {{Transverse expansion of hot
  magnetized Bjorken flow in heavy ion collisions}},\ }\href
  {https://doi.org/10.1140/epjc/s10052-019-7099-3} {\bibfield  {journal}
  {\bibinfo  {journal} {Eur. Phys. J. C}\ }\textbf {\bibinfo {volume} {79}},\
  \bibinfo {pages} {619} (\bibinfo {year} {2019})},\ \Eprint
  {https://arxiv.org/abs/1710.01037} {arXiv:1710.01037 [nucl-th]} \BibitemShut
  {NoStop}%
\bibitem [{\citenamefont {Haddadi~Moghaddam}\ \emph
  {et~al.}(2020{\natexlab{b}})\citenamefont {Haddadi~Moghaddam}, \citenamefont
  {Azadegan}, \citenamefont {Kord},\ and\ \citenamefont
  {Alberico}}]{HaddadiMoghaddam:2019kus}%
  \BibitemOpen
  \bibfield  {author} {\bibinfo {author} {\bibfnamefont {M.}~\bibnamefont
  {Haddadi~Moghaddam}}, \bibinfo {author} {\bibfnamefont {B.}~\bibnamefont
  {Azadegan}}, \bibinfo {author} {\bibfnamefont {A.~F.}\ \bibnamefont {Kord}},\
  and\ \bibinfo {author} {\bibfnamefont {W.~M.}\ \bibnamefont {Alberico}},\
  }\bibfield  {title} {\bibinfo {title} {{Radial Flow Induced by Inhomogeneous
  Magnetic Field in Heavy Ion Collisions}},\ }\href
  {https://doi.org/10.1007/978-3-030-53448-6_73} {\bibfield  {journal}
  {\bibinfo  {journal} {Springer Proc. Phys.}\ }\textbf {\bibinfo {volume}
  {250}},\ \bibinfo {pages} {465} (\bibinfo {year} {2020}{\natexlab{b}})},\
  \Eprint {https://arxiv.org/abs/1911.13209} {arXiv:1911.13209 [nucl-th]}
  \BibitemShut {NoStop}%
\bibitem [{\citenamefont {Inghirami}\ \emph {et~al.}(2016)\citenamefont
  {Inghirami}, \citenamefont {Del~Zanna}, \citenamefont {Beraudo},
  \citenamefont {Moghaddam}, \citenamefont {Becattini},\ and\ \citenamefont
  {Bleicher}}]{Inghirami:2016iru}%
  \BibitemOpen
  \bibfield  {author} {\bibinfo {author} {\bibfnamefont {G.}~\bibnamefont
  {Inghirami}}, \bibinfo {author} {\bibfnamefont {L.}~\bibnamefont
  {Del~Zanna}}, \bibinfo {author} {\bibfnamefont {A.}~\bibnamefont {Beraudo}},
  \bibinfo {author} {\bibfnamefont {M.~H.}\ \bibnamefont {Moghaddam}}, \bibinfo
  {author} {\bibfnamefont {F.}~\bibnamefont {Becattini}},\ and\ \bibinfo
  {author} {\bibfnamefont {M.}~\bibnamefont {Bleicher}},\ }\bibfield  {title}
  {\bibinfo {title} {{Numerical magneto-hydrodynamics for relativistic nuclear
  collisions}},\ }\href {https://doi.org/10.1140/epjc/s10052-016-4516-8}
  {\bibfield  {journal} {\bibinfo  {journal} {Eur. Phys. J. C}\ }\textbf
  {\bibinfo {volume} {76}},\ \bibinfo {pages} {659} (\bibinfo {year} {2016})},\
  \Eprint {https://arxiv.org/abs/1609.03042} {arXiv:1609.03042 [hep-ph]}
  \BibitemShut {NoStop}%
\bibitem [{\citenamefont {Inghirami}\ \emph {et~al.}(2018)\citenamefont
  {Inghirami}, \citenamefont {Del~Zanna}, \citenamefont {Beraudo},
  \citenamefont {Haddadi~Moghaddam}, \citenamefont {Becattini},\ and\
  \citenamefont {Bleicher}}]{Inghirami:2018ziv}%
  \BibitemOpen
  \bibfield  {author} {\bibinfo {author} {\bibfnamefont {G.}~\bibnamefont
  {Inghirami}}, \bibinfo {author} {\bibfnamefont {L.}~\bibnamefont
  {Del~Zanna}}, \bibinfo {author} {\bibfnamefont {A.}~\bibnamefont {Beraudo}},
  \bibinfo {author} {\bibfnamefont {M.}~\bibnamefont {Haddadi~Moghaddam}},
  \bibinfo {author} {\bibfnamefont {F.}~\bibnamefont {Becattini}},\ and\
  \bibinfo {author} {\bibfnamefont {M.}~\bibnamefont {Bleicher}},\ }\bibfield
  {title} {\bibinfo {title} {{Magneto-hydrodynamic simulations of Heavy Ion
  Collisions with ECHO-QGP}},\ }\href
  {https://doi.org/10.1088/1742-6596/1024/1/012043} {\bibfield  {journal}
  {\bibinfo  {journal} {J. Phys. Conf. Ser.}\ }\textbf {\bibinfo {volume}
  {1024}},\ \bibinfo {pages} {012043} (\bibinfo {year} {2018})}\BibitemShut
  {NoStop}%
\bibitem [{\citenamefont {Roy}\ \emph {et~al.}(2017)\citenamefont {Roy},
  \citenamefont {Pu}, \citenamefont {Rezzolla},\ and\ \citenamefont
  {Rischke}}]{Roy:2017yvg}%
  \BibitemOpen
  \bibfield  {author} {\bibinfo {author} {\bibfnamefont {V.}~\bibnamefont
  {Roy}}, \bibinfo {author} {\bibfnamefont {S.}~\bibnamefont {Pu}}, \bibinfo
  {author} {\bibfnamefont {L.}~\bibnamefont {Rezzolla}},\ and\ \bibinfo
  {author} {\bibfnamefont {D.~H.}\ \bibnamefont {Rischke}},\ }\bibfield
  {title} {\bibinfo {title} {{Effect of intense magnetic fields on reduced-MHD
  evolution in $\sqrt{s_{\rm NN}}$ = 200 GeV Au+Au collisions}},\ }\href
  {https://doi.org/10.1103/PhysRevC.96.054909} {\bibfield  {journal} {\bibinfo
  {journal} {Phys. Rev. C}\ }\textbf {\bibinfo {volume} {96}},\ \bibinfo
  {pages} {054909} (\bibinfo {year} {2017})},\ \Eprint
  {https://arxiv.org/abs/1706.05326} {arXiv:1706.05326 [nucl-th]} \BibitemShut
  {NoStop}%
\bibitem [{\citenamefont {Nakamura}\ \emph {et~al.}(2023)\citenamefont
  {Nakamura}, \citenamefont {Miyoshi}, \citenamefont {Nonaka},\ and\
  \citenamefont {Takahashi}}]{Nakamura:2022wqr}%
  \BibitemOpen
  \bibfield  {author} {\bibinfo {author} {\bibfnamefont {K.}~\bibnamefont
  {Nakamura}}, \bibinfo {author} {\bibfnamefont {T.}~\bibnamefont {Miyoshi}},
  \bibinfo {author} {\bibfnamefont {C.}~\bibnamefont {Nonaka}},\ and\ \bibinfo
  {author} {\bibfnamefont {H.~R.}\ \bibnamefont {Takahashi}},\ }\bibfield
  {title} {\bibinfo {title} {{Relativistic resistive magneto-hydrodynamics code
  for high-energy heavy-ion collisions}},\ }\href
  {https://doi.org/10.1140/epjc/s10052-023-11343-y} {\bibfield  {journal}
  {\bibinfo  {journal} {Eur. Phys. J. C}\ }\textbf {\bibinfo {volume} {83}},\
  \bibinfo {pages} {229} (\bibinfo {year} {2023})},\ \Eprint
  {https://arxiv.org/abs/2211.02310} {arXiv:2211.02310 [nucl-th]} \BibitemShut
  {NoStop}%
\bibitem [{\citenamefont {Fran{\c{c}}{\~a}o}\ \emph {et~al.}(2026)\citenamefont
  {Fran{\c{c}}{\~a}o}, \citenamefont {Sola}, \citenamefont {Pala},
  \citenamefont {Grassi}, \citenamefont {Giannini},\ and\ \citenamefont
  {Denicol}}]{Francao:2026zed}%
  \BibitemOpen
  \bibfield  {author} {\bibinfo {author} {\bibfnamefont {V.~S.}\ \bibnamefont
  {Fran{\c{c}}{\~a}o}}, \bibinfo {author} {\bibfnamefont {J.~d.~O.}\
  \bibnamefont {Sola}}, \bibinfo {author} {\bibfnamefont {K.~P.}\ \bibnamefont
  {Pala}}, \bibinfo {author} {\bibfnamefont {F.}~\bibnamefont {Grassi}},
  \bibinfo {author} {\bibfnamefont {A.~V.}\ \bibnamefont {Giannini}},\ and\
  \bibinfo {author} {\bibfnamefont {G.~S.}\ \bibnamefont {Denicol}},\
  }\bibfield  {title} {\bibinfo {title} {{Relativistic Viscous Hydrodynamics
  coupled to Electromagnetic Fields: Analytical Solutions and Numerical
  Benchmarks}},\ }\href@noop {} {\  (\bibinfo {year} {2026})},\ \Eprint
  {https://arxiv.org/abs/2612.07631} {arXiv:2612.07631 [nucl-th]} \BibitemShut
  {NoStop}%
\bibitem [{\citenamefont {Dash}\ and\ \citenamefont
  {Panda}(2024)}]{Dash:2023kvr}%
  \BibitemOpen
  \bibfield  {author} {\bibinfo {author} {\bibfnamefont {A.}~\bibnamefont
  {Dash}}\ and\ \bibinfo {author} {\bibfnamefont {A.~K.}\ \bibnamefont
  {Panda}},\ }\bibfield  {title} {\bibinfo {title} {{Charged participants and
  their electromagnetic fields in an expanding fluid}},\ }\href
  {https://doi.org/10.1016/j.physletb.2023.138342} {\bibfield  {journal}
  {\bibinfo  {journal} {Phys. Lett. B}\ }\textbf {\bibinfo {volume} {848}},\
  \bibinfo {pages} {138342} (\bibinfo {year} {2024})},\ \Eprint
  {https://arxiv.org/abs/2304.12977} {arXiv:2304.12977 [hep-th]} \BibitemShut
  {NoStop}%
\bibitem [{{DLMF}()}]{DLMF}%
  \BibitemOpen
  {DLMF},\ \href@noop {} {\bibinfo {title} {{NIST Digital Library of
  Mathematical Functions}}},\ \bibinfo {howpublished}
  {\url{https://dlmf.nist.gov/}},\ \bibinfo {note} {chapter 13: Confluent
  Hypergeometric Functions}\BibitemShut {NoStop}%
\bibitem [{\citenamefont {Ding}\ \emph {et~al.}(2011)\citenamefont {Ding},
  \citenamefont {Francis}, \citenamefont {Kaczmarek}, \citenamefont {Karsch},
  \citenamefont {Laermann},\ and\ \citenamefont {Soeldner}}]{Ding:2010ga}%
  \BibitemOpen
  \bibfield  {author} {\bibinfo {author} {\bibfnamefont {H.~T.}\ \bibnamefont
  {Ding}}, \bibinfo {author} {\bibfnamefont {A.}~\bibnamefont {Francis}},
  \bibinfo {author} {\bibfnamefont {O.}~\bibnamefont {Kaczmarek}}, \bibinfo
  {author} {\bibfnamefont {F.}~\bibnamefont {Karsch}}, \bibinfo {author}
  {\bibfnamefont {E.}~\bibnamefont {Laermann}},\ and\ \bibinfo {author}
  {\bibfnamefont {W.}~\bibnamefont {Soeldner}},\ }\bibfield  {title} {\bibinfo
  {title} {{Thermal dilepton rate and electrical conductivity: An analysis of
  vector current correlation functions in quenched lattice QCD}},\ }\href
  {https://doi.org/10.1103/PhysRevD.83.034504} {\bibfield  {journal} {\bibinfo
  {journal} {Phys. Rev. D}\ }\textbf {\bibinfo {volume} {83}},\ \bibinfo
  {pages} {034504} (\bibinfo {year} {2011})},\ \Eprint
  {https://arxiv.org/abs/1012.4963} {arXiv:1012.4963 [hep-lat]} \BibitemShut
  {NoStop}%
\bibitem [{\citenamefont {Becattini}\ \emph {et~al.}(2017)\citenamefont
  {Becattini}, \citenamefont {Karpenko}, \citenamefont {Lisa}, \citenamefont
  {Upsal},\ and\ \citenamefont {Voloshin}}]{Becattini:2016gvu}%
  \BibitemOpen
  \bibfield  {author} {\bibinfo {author} {\bibfnamefont {F.}~\bibnamefont
  {Becattini}}, \bibinfo {author} {\bibfnamefont {I.}~\bibnamefont {Karpenko}},
  \bibinfo {author} {\bibfnamefont {M.}~\bibnamefont {Lisa}}, \bibinfo {author}
  {\bibfnamefont {I.}~\bibnamefont {Upsal}},\ and\ \bibinfo {author}
  {\bibfnamefont {S.}~\bibnamefont {Voloshin}},\ }\bibfield  {title} {\bibinfo
  {title} {{Global hyperon polarization at local thermodynamic equilibrium with
  vorticity, magnetic field and feed-down}},\ }\href
  {https://doi.org/10.1103/PhysRevC.95.054902} {\bibfield  {journal} {\bibinfo
  {journal} {Phys. Rev. C}\ }\textbf {\bibinfo {volume} {95}},\ \bibinfo
  {pages} {054902} (\bibinfo {year} {2017})},\ \Eprint
  {https://arxiv.org/abs/1610.02506} {arXiv:1610.02506 [nucl-th]} \BibitemShut
  {NoStop}%
\bibitem [{\citenamefont {Abdulhamid}\ \emph {et~al.}(2023)\citenamefont
  {Abdulhamid} \emph {et~al.}}]{STAR:2023nvo}%
  \BibitemOpen
  \bibfield  {author} {\bibinfo {author} {\bibfnamefont {M.~I.}\ \bibnamefont
  {Abdulhamid}} \emph {et~al.} (\bibinfo {collaboration} {STAR}),\ }\bibfield
  {title} {\bibinfo {title} {{Global polarization of {\ensuremath{\Lambda}} and
  {\ensuremath{\Lambda}}{\textasciimacron} hyperons in Au+Au collisions at
  sNN=19.6 and 27 GeV}},\ }\href {https://doi.org/10.1103/PhysRevC.108.014910}
  {\bibfield  {journal} {\bibinfo  {journal} {Phys. Rev. C}\ }\textbf {\bibinfo
  {volume} {108}},\ \bibinfo {pages} {014910} (\bibinfo {year} {2023})},\
  \Eprint {https://arxiv.org/abs/2305.08705} {arXiv:2305.08705 [nucl-ex]}
  \BibitemShut {NoStop}%
\bibitem [{\citenamefont {Adam}\ \emph {et~al.}(2019)\citenamefont {Adam} \emph
  {et~al.}}]{STAR:2019clv}%
  \BibitemOpen
  \bibfield  {author} {\bibinfo {author} {\bibfnamefont {J.}~\bibnamefont
  {Adam}} \emph {et~al.} (\bibinfo {collaboration} {STAR}),\ }\bibfield
  {title} {\bibinfo {title} {{First Observation of the Directed Flow of $D^{0}$
  and $\overline{D^0}$ in Au+Au Collisions at $\sqrt{s_{\rm NN}}$ = 200 GeV}},\
  }\href {https://doi.org/10.1103/PhysRevLett.123.162301} {\bibfield  {journal}
  {\bibinfo  {journal} {Phys. Rev. Lett.}\ }\textbf {\bibinfo {volume} {123}},\
  \bibinfo {pages} {162301} (\bibinfo {year} {2019})},\ \Eprint
  {https://arxiv.org/abs/1905.02052} {arXiv:1905.02052 [nucl-ex]} \BibitemShut
  {NoStop}%
\bibitem [{\citenamefont {Acharya}\ \emph {et~al.}(2020)\citenamefont {Acharya}
  \emph {et~al.}}]{ALICE:2019sgg}%
  \BibitemOpen
  \bibfield  {author} {\bibinfo {author} {\bibfnamefont {S.}~\bibnamefont
  {Acharya}} \emph {et~al.} (\bibinfo {collaboration} {ALICE}),\ }\bibfield
  {title} {\bibinfo {title} {{Probing the effects of strong electromagnetic
  fields with charge-dependent directed flow in Pb-Pb collisions at the LHC}},\
  }\href {https://doi.org/10.1103/PhysRevLett.125.022301} {\bibfield  {journal}
  {\bibinfo  {journal} {Phys. Rev. Lett.}\ }\textbf {\bibinfo {volume} {125}},\
  \bibinfo {pages} {022301} (\bibinfo {year} {2020})},\ \Eprint
  {https://arxiv.org/abs/1910.14406} {arXiv:1910.14406 [nucl-ex]} \BibitemShut
  {NoStop}%
\end{thebibliography}%
\end{document}